\documentclass[10pt,twocolumn,letterpaper]{article}

\usepackage{float}
\usepackage[nospread,noshrink]{cuted}
\usepackage[pagenumbers]{cvpr}
\usepackage[switch,mathlines]{lineno}

\usepackage{pifont}
\usepackage{bm}
\usepackage{multirow}

\usepackage{colortbl}
\definecolor{oursrow}{RGB}{242,240,255}

\definecolor{cvprblue}{rgb}{0.21,0.49,0.74}
\usepackage[pagebackref,breaklinks,colorlinks,allcolors=cvprblue]{hyperref}

\def\confName{CVPR}
\def\confYear{2027}

\title{KBMAC: Knowledge Boundary-Grounded Multi-Agent Collaboration for Medical Report Generation}

\author{\begin{minipage}{\dimexpr\textwidth-2\tabcolsep\relax}
\centering
{\normalsize Guanyu Chen\textsuperscript{1,2}, Kaiyan Wang\textsuperscript{3}, Jingchi Liao\textsuperscript{4}, Jiayu Qian\textsuperscript{5}, Huarui Liu\textsuperscript{1,2},
Yang Xu\textsuperscript{1}, Qiankun Li\textsuperscript{5,*}, Xianjun Yang\textsuperscript{1,*}\endgraf}
\smallskip
{\small
\mbox{\textsuperscript{1}Hefei Institutes of Physical Science, Chinese Academy of Sciences}\quad \mbox{\textsuperscript{2}University of Science and Technology of China}\\
\mbox{\textsuperscript{3}Anhui University}\quad \mbox{\textsuperscript{4}Duke-NUS Medical School}\quad \mbox{\textsuperscript{5}Nanyang Technological University}\endgraf}
\end{minipage}}

\makeatletter
\renewenvironment{abstract}{\par\setlength{\parskip}{0pt}\centerline{\large\bfseries Abstract}\vspace*{6pt}\itshape\ignorespaces
}{\par\vspace*{3pt}}
\makeatother
\makeatletter
\let\preprintSavedTextbottom\@textbottom
\newcount\preprintGapPhase
\AddToHook{shipout/after}{\ifcase\preprintGapPhase
    \ifnum\value{page}=7
      \global\preprintGapPhase=1
      \gdef\@textbottom{\vskip\z@\@plus.0001fil}\fi
  \or
    \global\let\@textbottom\preprintSavedTextbottom
    \global\preprintGapPhase=2
  \fi
}
\makeatother

\begin{document}
\maketitle
\begingroup\renewcommand{\thefootnote}{*}\footnotetext[1]{Corresponding authors.}\endgroup

\begin{abstract}

Medical report generation (MRG) is a clinically important task that requires accurate interpretation of imaging findings, appropriate assessment of diagnostic uncertainty, and reliable guidance for patient management. Recent Medical Large Vision-Language Models (Med-LVLMs) have advanced automated reporting by integrating visual perception with powerful language generation. However, limited visual grounding and reliance on linguistic priors may lead to overinterpretation of imaging findings and unsupported diagnoses beyond the modality's capabilities. Existing hallucination mitigation methods improve generation quality and clinical grounding but often lack explicit diagnostic boundary constraints and systematic clinical verification.
 To address these challenges, we propose \textbf{KBMAC}, a modality-specific knowledge boundary-guided multi-agent framework that emulates clinical reporting workflows. First, we introduce \textbf{Modality-Specific Knowledge Boundary Rules} to characterize finding assessability, descriptive granularity, and diagnostic support strength, constraining unsupported clinical inferences. Second, we develop a \textbf{Clinically Inspired Multi-Agent Reporting and Consultation} mechanism that integrates specialist interpretation, evidence consultation, logical and boundary verification, and iterative refinement through multi-expert consultation. Experiments on IU-Xray and MIMIC-CXR demonstrate that KBMAC achieves the best overall performance among evaluated methods on both datasets. Notably, on IU-Xray, our method achieves METEOR and RadGraph F1 scores of \textbf{36.30} and \textbf{26.43}, surpassing the strongest baselines by \textbf{3.87} and \textbf{4.60} points, respectively.
\end{abstract}

\begingroup

\section{Introduction}
\label{sec:intro}

\begin{figure}[t]
    \centering
    \includegraphics[width=\linewidth]{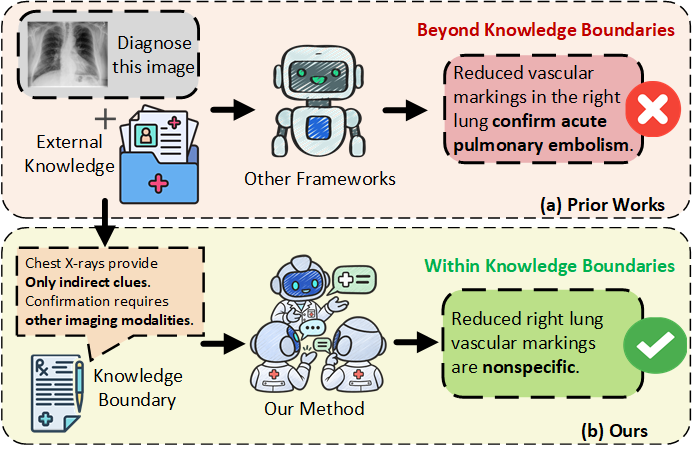}
    \caption{Motivation for knowledge boundary-guided multi-agent reporting. (a) An illustrative unsupported diagnostic inference despite external knowledge. (b) Modality-specific boundary rules guide the agents toward a description consistent with the available imaging evidence.}
    \label{fig:knowledge_boundary_motivation}
\end{figure}

Medical report generation (MRG) is a critical application of Artificial Intelligence (AI), bridging imaging examinations and clinical decision-making~\cite{esteva2019guide,miccai-two,tu2024towards}. Recent Medical Large Vision-Language Models (Med-LVLMs) have shown promising capabilities in visual understanding, medical reasoning, and automated reporting~\cite{llava-med,miccai-one,miccai-three}. However, their reliance on powerful language models, coupled with limited visual grounding, may lead to an overdependence on linguistic priors. Consequently, models may overlook visual evidence or overinterpret imaging findings, producing unsupported diagnoses that exceed the imaging modality's diagnostic capabilities~\cite{chang2025medheval,huang2025survey}. In high-stakes healthcare, such hallucinations can mislead clinical decisions and compromise patient safety~\cite{royer2026multimedevalbenchmarktoolkitevaluating,xia2024cares}.

Existing approaches to mitigating medical hallucinations can be broadly categorized into decoding-based, multimodal RAG-based, and multi-agent methods. Decoding-based methods, improve generation reliability by modifying decoding strategies without additional training~\cite{DoLa,Opera,VCD}. Multimodal RAG methods, enhance factual grounding through external knowledge retrieval and context selection~\cite{meddr,rule,MMedRAG}. However, these approaches primarily focus on generation quality and knowledge supplementation, without explicitly constraining diagnostic inferences according to modality-specific capabilities. Consequently, models may overinterpret imaging findings or treat retrieved knowledge as patient-specific evidence, producing clinically plausible yet unsupported diagnoses.

Multi-agent methods further improve medical report generation through collaborative reasoning, evidence consultation, and report verification~\cite{cxragent}. However, collaboration alone does not guarantee clinical reliability, as unsupported diagnostic conclusions may persist or even be reinforced during agent interactions. As illustrated in Fig.~\ref{fig:knowledge_boundary_motivation}, even with external knowledge and multi-agent collaboration, models may overinterpret nonspecific imaging findings, whereas modality-specific knowledge boundary rules can guide evidence-consistent diagnostic reasoning. Moreover, existing approaches often lack a unified clinical workflow that integrates specialist interpretation, logical consistency checking, and diagnostic boundary verification.

To address these challenges, we propose \textbf{KBMAC}, a modality-specific knowledge boundary-guided multi-agent framework that emulates clinical reporting workflows for medical report generation. First, we introduce \textbf{Modality-Specific Knowledge Boundary Rules} to characterize finding assessability, descriptive granularity, and permissible diagnostic inferences, explicitly constraining conclusions beyond the imaging modality's capabilities. Second, we develop a \textbf{Clinically Inspired Multi-Agent Reporting and Consultation} mechanism that emulates clinical reporting workflows. A Task Agent coordinates domain-specific interpretation and dual-branch retrieval of historical evidence and boundary rules. Specialized agents then perform report generation, logical consistency checking, diagnostic boundary verification, and targeted revision, followed by multi-agent consultation to refine the final report. By integrating explicit diagnostic constraints with collaborative clinical verification, KBMAC aims to improve evidence-grounded reporting and reduce unsupported diagnostic inferences.
Experiments on IU-Xray and MIMIC-CXR demonstrate that KBMAC consistently outperforms existing methods, achieving state-of-the-art performance on both datasets. Notably, on IU-Xray, our method achieves METEOR and RadGraph F1 scores of \textbf{36.30} and \textbf{26.43}, surpassing the strongest baselines for the two metrics by \textbf{3.87} and \textbf{4.60} points, respectively.

Our main contributions are summarized as follows:

\ding{182}~We propose \textbf{KBMAC}, a modality-specific knowledge boundary-guided multi-agent framework that emulates clinical reporting workflows, integrating explicit diagnostic constraints with collaborative verification for reliable medical report generation.

\ding{183}~We introduce \textbf{Modality-Specific Knowledge Boundary Rules}, which characterize finding assessability, descriptive granularity, and diagnostic support strength to distinguish imaging-supported observations from inferences beyond the modality's diagnostic capabilities.

\ding{184}~We develop a \textbf{Clinically Inspired Multi-Agent Reporting and Consultation} mechanism, which integrates specialist interpretation, evidence consultation, logical and boundary verification, and multi-expert consultation for iterative report refinement.
\par\endgroup
\begin{figure*}[t]
\centering
\includegraphics[width=\textwidth]{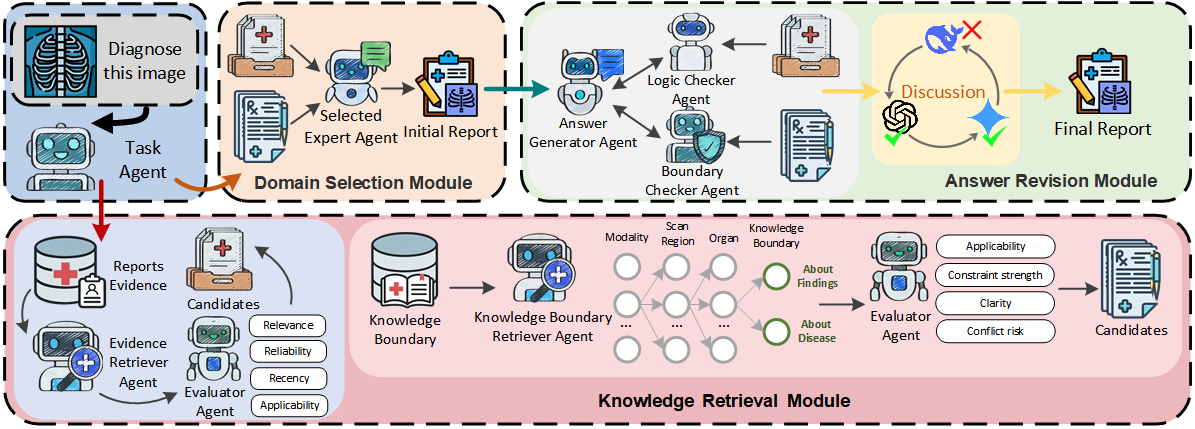}
\caption{Overview of KBMAC for medical report generation, with a Task Agent for retrieval task planning and expert allocation, a Knowledge Retrieval Module for acquiring reports evidence and knowledge boundary candidates, a Domain Selection Module for initial report generation with selected experts, and an Answer Revision Module for report revision to obtain the final report.}
\label{fig:framework}
\end{figure*}

\section{Related Work}
\label{sec:related_work}

\subsection{Hallucination Mitigation in Med-LVLMs}

Existing hallucination mitigation approaches mainly include decoding-based and retrieval-augmented methods. DoLa contrasts predictions from different transformer layers to improve factuality, while OPERA employs over-trust penalties and retrospection during decoding to suppress hallucinations~\cite{DoLa,Opera}. VCD further reduces visual hallucinations by contrasting predictions from original and perturbed images~\cite{VCD}. Beyond decoding, retrieval-augmented methods enhance factual grounding through external knowledge. MedDr combines diagnosis-guided medical vision-language learning with retrieval-augmented inference~\cite{meddr}. FactMM-RAG employs RadGraph-derived factual supervision to train a multimodal retriever for clinically relevant reference reports~\cite{FactMMARG}. RULE calibrates the number of retrieved contexts and introduces preference alignment to mitigate overreliance on external knowledge~\cite{rule}. MMed-RAG further integrates domain-aware retrieval, adaptive context selection, and preference fine-tuning to improve medical factuality~\cite{MMedRAG}. Despite these advances, existing methods primarily emphasize generation reliability and knowledge relevance, without explicitly constraining diagnostic inferences according to modality-specific capabilities.

\subsection{Multi-Agent Medical Report Generation}

Agent-based and multi-agent approaches have increasingly been explored in medical image analysis through tool coordination, specialized reasoning, and collaborative verification. MedRAX integrates specialized chest X-ray analysis tools within an agent-driven framework for multimodal clinical reasoning~\cite{medrax}. CXRAgent employs evidence-guided tool invocation and expert collaboration for chest X-ray interpretation~\cite{cxragent}.
Beyond chest radiography, MARCH emulates hierarchical radiology workflows through resident drafting, specialist revision, and attending-led consensus for CT report generation~\cite{march}. MAM organizes specialized clinical agents for collaborative multimodal medical diagnosis~\cite{mam}, while WSI-Agents integrates task allocation and multi-agent verification for whole-slide pathology analysis~\cite{wsiagents}. Despite these advances, collaborative reasoning and expert consensus do not inherently ensure that diagnostic conclusions stay within what the imaging modality can establish in a given examination.

\section{Methodology}
\label{sec:methodology}

\subsection{Overview}
\label{subsec:overview}

As illustrated in Fig.~\ref{fig:framework}, KBMAC formulates medical report generation as a modality-specific knowledge boundary-guided multi-agent process inspired by clinical reporting workflows. Given a set of medical images $\mathcal{I}=\{I_1,\ldots,I_V\}$ and a reporting instruction $q$, the framework aims to generate a clinically accurate report while ensuring that diagnostic conclusions remain within the imaging modality's capabilities. The Task Agent first interprets the task and coordinates subsequent processing. The Knowledge Retrieval Module then retrieves historical report evidence $\hat{\mathcal{E}}$ and applicable knowledge boundary rules $\hat{\mathcal{R}}$ through two complementary branches. The Domain Selection Module assigns an appropriate specialist agent to generate an initial report based on the input images and retrieved context. Subsequently, the Answer Revision Module employs a Logic Checker Agent and a Boundary Checker Agent to identify clinical inconsistencies and unsupported diagnostic inferences. Guided by their feedback, the Answer Generator Agent iteratively refines the report, followed by multi-expert consultation until a majority of agents approves the final output. The overall process of generating the report is formulated as
\begin{equation}
    \hat{y} = \mathcal{F}_{\mathrm{MA}}
    (\mathcal{I}, q, \hat{\mathcal{E}}, \hat{\mathcal{R}}),
\end{equation}
where $\hat{\mathcal{E}}$ provides historical clinical references, while $\hat{\mathcal{R}}$ specifies modality-specific constraints on diagnostic inferences drawn from those images.

\subsection{Modality-Specific Knowledge Boundary Rules}
\label{subsec:rules}

Medical imaging modalities differ in their observational capabilities and diagnostic limitations. However, Med-LVLMs may overinterpret imaging findings by relying on linguistic priors, producing diagnostic conclusions that exceed the evidence available from a given examination. To address this issue, we introduce Modality-Specific Knowledge Boundary Rules, which explicitly constrain medical image interpretation from three perspectives: finding assessability, descriptive granularity, and the strength of evidence supporting a diagnosis.

\noindent\textbf{Knowledge Boundary Representation.}
We organize modality-specific knowledge boundaries into structured rules that specify the applicable imaging modality, anatomical scope, target findings or diseases, and supporting medical evidence. Each rule characterizes what can be reliably observed, which descriptive attributes are permissible, and what diagnostic conclusions can be supported. Given an imaging modality $m$ and anatomical scope $a$, the framework retrieves applicable rules $\hat{\mathcal{R}}$ to guide subsequent report generation and verification. Unlike general medical knowledge, these rules explicitly distinguish observable imaging evidence from higher-level clinical inferences, preventing medically plausible associations from being treated as sufficient diagnostic evidence.

\noindent\textbf{Finding-Level Knowledge Boundaries.}
Finding-level rules define whether a particular imaging feature can be assessed and how precisely it can be described. Let $\mathcal{A}_{m,a}$ denote the set of assessable findings under modality $m$ and anatomical scope $a$, and let $\mathcal{D}_{m,a}(f)$ represent the permissible descriptive attributes of finding $f$. A finding claim $z_f$ should satisfy both of these constraints
\begin{equation}
f \in \mathcal{A}_{m,a},
\qquad
\operatorname{Attr}(z_f) \subseteq \mathcal{D}_{m,a}(f),
\label{eq:finding_boundary}
\end{equation}
where $\operatorname{Attr}(z_f)$ denotes the attributes expressed in the generated claim. This constraint prevents models from describing imaging characteristics beyond the modality's observational capabilities. Importantly, finding assessability does not imply its presence in the current image, which must be determined from visual evidence.

\noindent\textbf{Disease-Level Knowledge Boundaries.}
Disease-level rules further constrain diagnostic inferences by specifying the supporting findings, their required combinations, and permissible diagnostic certainty. Let $\mathcal{F}$ denote the candidate imaging findings and $\ell(z_d)$ the certainty level expressed in a diagnostic claim $z_d$ concerning disease $d$. The diagnostic inference should satisfy
\begin{equation}
\ell(z_d) \preceq
\ell_{m,a}^{\max}(d \mid \mathcal{F},\hat{\mathcal{R}}),
\label{eq:diagnostic_boundary}
\end{equation}
where $\ell_{m,a}^{\max}$ represents the maximum diagnostic certainty supported by the available findings and applicable boundary rules, and $\preceq$ denotes an ordering of diagnostic certainty levels. This formulation prevents non-specific imaging findings from being elevated into definitive disease diagnoses without sufficient support.

\subsection{Clinically Inspired Multi-Agent Reporting and Consultation}
\label{subsec:multiagent}

Inspired by clinical radiology workflows, we develop a multi-agent framework that integrates task coordination, evidence consultation, specialist interpretation, diagnostic verification, and multi-expert consultation. Specialized agents collaborate to generate and progressively refine medical reports under modality-specific knowledge boundary constraints during report revision.

\noindent\textbf{Task Agent.}
The Task Agent coordinates the reporting process by interpreting the input images $\mathcal{I}$ and instruction $q$. It identifies the imaging modality, anatomical scope, and reporting requirements to select an appropriate domain expert. Based on preliminary image analysis, it further constructs two query sets, $Q_E$ and $Q_R$, for retrieving historical report evidence and applicable knowledge boundary rules, respectively. These task-specific queries guide subsequent evidence acquisition and diagnostic verification.

\medskip
\noindent\textbf{Knowledge Retrieval Module.}
To provide complementary clinical references and diagnostic constraints, we employ two retrieval branches operated by the Evidence Retriever Agent and Knowledge Boundary Retriever Agent. Both branches follow a unified retrieval formulation:
\begin{equation}
s_b^{\mathrm{ret}}(x)
=\mathbf{w}_b^\top\boldsymbol{\phi}_b(Q_b,x),
\quad b\in\{E,R\},
\label{eq:retrieval_score}
\end{equation}
where $E$ and $R$ denote the evidence and rule branches, respectively. The retrieval features are defined as
$\boldsymbol{\phi}_E=g(Q_E,W_d)$ and
$\boldsymbol{\phi}_R=
[g(Q_R,W_r^{\mathrm{target}}),
g(Q_R,W_r^{\mathrm{scope}})]^\top$,
where $g(Q,W)=|Q\cap W|/\max(1,|Q|)$ measures lexical overlap. Here, $W_d$ contains the terms from historical report $d$, while $W_r^{\mathrm{target}}$ and $W_r^{\mathrm{scope}}$ describe the diagnostic targets and imaging scope of rule $r$.

The highest-ranked candidates from both branches are further assessed by an Evaluator Agent. Historical reports are evaluated according to relevance, reliability, recency, and applicability, whereas boundary rules are assessed based on applicability, constraint strength, clarity, and conflict risk. Their normalized scores are aggregated using branch-specific weights as
\begin{equation}
s_b^{\mathrm{eval}}(x)
=\boldsymbol{\alpha}_b^\top\mathbf{u}_b(x),
\quad b\in\{E,R\},
\label{eq:evidence_evaluation}
\end{equation}
where $\mathbf{u}_b(x)\in[0,1]^4$ represents the corresponding evaluation scores. For rule evaluation, the conflict-risk component is converted to $1-\rho_r$. The weighting vectors are fixed as $\boldsymbol{\alpha}_E=(0.45,0.25,0.10,0.20)^\top$ and $\boldsymbol{\alpha}_R=(0.45,0.25,0.20,0.10)^\top$.

Candidates are reranked by their evaluation scores and filtered using branch-specific thresholds to remove low-scoring noise from the retrieved candidates.
\begin{equation}
\textcolor{black}{
\hat{\mathcal{K}}_b=
\left\{
x\in\mathcal{C}_b:
s_b^{\mathrm{eval}}(x)\geq\tau_b
\right\},
\quad b\in\{E,R\},
}
\label{eq:knowledge_selection}
\end{equation}
where $\mathcal{C}_b$ denotes the initial retrieval candidates and $\tau_b$ is the filtering threshold. The two branches produce the final historical evidence set $\hat{\mathcal{E}}=\hat{\mathcal{K}}_E$ and boundary rule set $\hat{\mathcal{R}}=\hat{\mathcal{K}}_R$. Historical reports serve as clinical precedents, while boundary rules constrain permissible diagnostic inferences rather than providing patient-specific evidence.

\medskip
\noindent\textbf{Domain Selection Module.}
Following task coordination, the Domain Selection Module activates the selected specialist agent to generate an initial report. This process of selection and generation is formulated as
\begin{equation}
\begin{aligned}
d^* &= \pi_{\mathrm{task}}(\mathcal{I},q),\\
\hat{y}^{(0)}
&=G_{d^*}(\mathcal{I},q,\hat{\mathcal{E}},\hat{\mathcal{R}}),
\end{aligned}
\label{eq:expert_generation}
\end{equation}
where $\pi_{\mathrm{task}}$ denotes expert selection and $G_{d^*}$ represents the corresponding domain expert. The initial report $\hat{y}^{(0)}$ is grounded in the current images, with historical evidence providing contextual references and boundary rules guiding diagnostic interpretation of the current examination.

\medskip
\noindent\textbf{Answer Revision Module.}
To emulate clinical report review and multidisciplinary consultation, we introduce a two-stage refinement mechanism comprising diagnostic verification and multi-expert consultation.

\textit{Diagnostic Verification.}
The Logic Checker Agent evaluates factual consistency, potential omissions, and contradictions between imaging observations and reported conclusions. In parallel, the Boundary Checker Agent examines whether diagnostic statements comply with the applicable modality-specific rules. When new diagnostic claims emerge, additional matching rules are dynamically retrieved to maintain boundary coverage.

At iteration $t$, let $\mathcal{D}_t$ denote the newly introduced diagnostic claims. The updated rule set and report revision at each iteration are expressed as
\begin{equation}
\begin{aligned}
\mathcal{R}^{(t)}
&=\hat{\mathcal{R}}\cup
\operatorname{Retrieve}_{\mathcal{B}}(\mathcal{D}_t),\\
\hat{y}^{(t+1)}
&=G_{\mathrm{rev}}\left(
\hat{y}^{(t)},F_L^{(t)},F_B^{(t)}
\right),
\end{aligned}
\label{eq:iterative_revision}
\end{equation}
where $\mathcal{B}$ denotes the original boundary rule library, and $F_L^{(t)}$ and $F_B^{(t)}$ represent feedback from the Logic Checker and Boundary Checker, respectively. The Answer Generator Agent performs targeted revisions to resolve identified inconsistencies and boundary violations while preserving supported findings. The verification process terminates when both checks pass, the report stabilizes, or the maximum review iterations are reached.

\textit{Multi-Expert Consultation.}
Following diagnostic verification, multiple expert agents independently evaluate the revised report in terms of clinical completeness, evidence consistency, and diagnostic reliability. Their assessments are subsequently exchanged to identify disagreements and provide complementary feedback. The Answer Generator Agent incorporates these suggestions and resubmits the revised report for consultation.

Given $M$ participating agents, the approval ratio at discussion round $t$ is defined as
\begin{equation}
\gamma^{(t)}
=\frac{1}{M}
\sum_{j=1}^{M}
\mathbb{I}\left[v_j^{(t)}=\mathrm{approve}\right],
\label{eq:multiagent_consensus}
\end{equation}
where $v_j^{(t)}$ denotes the decision of the $j$-th agent. The consultation terminates when $\gamma^{(t)}>0.5$ or the maximum number of discussion rounds is reached. By integrating explicit boundary verification with iterative expert consultation, the framework supports evidence-grounded clinical reasoning and collaborative report refinement. \textbf{Appendix~B} provides the complete set of agent prompts and describes how the agents interact with one another.

\begin{table*}[t]
\centering
\caption{Model performance (\%) of different methods on medical report generation. We report ROUGE-L, METEOR, BERTScore-F1, RadGraph F1, and their average (Avg.). The best results are highlighted in bold, while \textcolor[HTML]{C00000}{red}/\textcolor[HTML]{0070C0}{blue} $\Delta$ values indicate improvements and decreases relative to LLaVA-Med-1.5, respectively.}
\label{tab:main_results}
\label{tab:llm_human_evaluation}
\footnotesize
\setlength{\tabcolsep}{1.5pt}
\renewcommand{\arraystretch}{1.18}
\resizebox{\textwidth}{!}{\begin{tabular}{@{}l|*{4}{rr|}rr|*{4}{rr|}rr@{}}
\toprule
\multirow{3}{*}{\textbf{Model / Method}} & \multicolumn{10}{c|}{\textbf{IU-Xray}} & \multicolumn{10}{c}{\textbf{MIMIC-CXR}} \\
\cmidrule(lr){2-11}\cmidrule(lr){12-21}
& \multicolumn{2}{c|}{ROUGE-L} & \multicolumn{2}{c|}{METEOR} & \multicolumn{2}{c|}{BERTScore} & \multicolumn{2}{c|}{RadGraph} & \multicolumn{2}{c|}{Avg.} & \multicolumn{2}{c|}{ROUGE-L} & \multicolumn{2}{c|}{METEOR} & \multicolumn{2}{c|}{BERTScore} & \multicolumn{2}{c|}{RadGraph} & \multicolumn{2}{c}{Avg.} \\
\cmidrule(lr){2-3}\cmidrule(lr){4-5}\cmidrule(lr){6-7}\cmidrule(lr){8-9}\cmidrule(lr){10-11}\cmidrule(lr){12-13}\cmidrule(lr){14-15}\cmidrule(lr){16-17}\cmidrule(lr){18-19}\cmidrule(lr){20-21}
& \multicolumn{1}{c}{Score} & \multicolumn{1}{c|}{$\Delta$} & \multicolumn{1}{c}{Score} & \multicolumn{1}{c|}{$\Delta$} & \multicolumn{1}{c}{Score} & \multicolumn{1}{c|}{$\Delta$} & \multicolumn{1}{c}{Score} & \multicolumn{1}{c|}{$\Delta$} & \multicolumn{1}{c}{Score} & \multicolumn{1}{c|}{$\Delta$} & \multicolumn{1}{c}{Score} & \multicolumn{1}{c|}{$\Delta$} & \multicolumn{1}{c}{Score} & \multicolumn{1}{c|}{$\Delta$} & \multicolumn{1}{c}{Score} & \multicolumn{1}{c|}{$\Delta$} & \multicolumn{1}{c}{Score} & \multicolumn{1}{c|}{$\Delta$} & \multicolumn{1}{c}{Score} & \multicolumn{1}{c}{$\Delta$} \\
\midrule
\rowcolor[HTML]{F3F3F3}
LLaVA-Med-1.5\citep{llava-med} & 12.26 & $\mathit{0.00}$ & 8.21 & $\mathit{0.00}$ & 49.56 & $\mathit{0.00}$ & 7.34 & $\mathit{0.00}$ & 19.34 & $\mathit{0.00}$ & 13.05 & $\mathit{0.00}$ & 11.16 & $\mathit{0.00}$ & 51.32 & $\mathit{0.00}$ & 2.79 & $\mathit{0.00}$ & 19.58 & $\mathit{0.00}$ \\
\midrule
\multicolumn{21}{c}{\textit{\textbf{Decoding-based hallucination mitigation methods}}} \\
\midrule
Greedy \citep{Greedy} & 15.38 & \textcolor[HTML]{C00000}{$\mathit{+3.12}$} & 12.69 & \textcolor[HTML]{C00000}{$\mathit{+4.48}$} & 55.63 & \textcolor[HTML]{C00000}{$\mathit{+6.07}$} & 7.08 & \textcolor[HTML]{0070C0}{$\mathit{-0.26}$} & 22.70 & \textcolor[HTML]{C00000}{$\mathit{+3.36}$} & 14.26 & \textcolor[HTML]{C00000}{$\mathit{+1.21}$} & 14.19 & \textcolor[HTML]{C00000}{$\mathit{+3.03}$} & 54.45 & \textcolor[HTML]{C00000}{$\mathit{+3.13}$} & 5.31 & \textcolor[HTML]{C00000}{$\mathit{+2.52}$} & 22.05 & \textcolor[HTML]{C00000}{$\mathit{+2.47}$} \\
Beam Search \citep{BeamSearch} & 16.21 & \textcolor[HTML]{C00000}{$\mathit{+3.95}$} & 13.17 & \textcolor[HTML]{C00000}{$\mathit{+4.96}$} & 54.39 & \textcolor[HTML]{C00000}{$\mathit{+4.83}$} & 7.71 & \textcolor[HTML]{C00000}{$\mathit{+0.37}$} & 22.87 & \textcolor[HTML]{C00000}{$\mathit{+3.53}$} & 14.74 & \textcolor[HTML]{C00000}{$\mathit{+1.69}$} & 14.43 & \textcolor[HTML]{C00000}{$\mathit{+3.27}$} & 53.51 & \textcolor[HTML]{C00000}{$\mathit{+2.19}$} & 5.98 & \textcolor[HTML]{C00000}{$\mathit{+3.19}$} & 22.17 & \textcolor[HTML]{C00000}{$\mathit{+2.59}$} \\
DoLa \citep{DoLa} & 15.82 & \textcolor[HTML]{C00000}{$\mathit{+3.56}$} & 12.72 & \textcolor[HTML]{C00000}{$\mathit{+4.51}$} & 55.69 & \textcolor[HTML]{C00000}{$\mathit{+6.13}$} & 7.24 & \textcolor[HTML]{0070C0}{$\mathit{-0.10}$} & 22.87 & \textcolor[HTML]{C00000}{$\mathit{+3.53}$} & 14.89 & \textcolor[HTML]{C00000}{$\mathit{+1.84}$} & 14.81 & \textcolor[HTML]{C00000}{$\mathit{+3.65}$} & 56.76 & \textcolor[HTML]{C00000}{$\mathit{+5.44}$} & 7.20 & \textcolor[HTML]{C00000}{$\mathit{+4.41}$} & 23.42 & \textcolor[HTML]{C00000}{$\mathit{+3.84}$} \\
OPERA \citep{Opera} & 14.70 & \textcolor[HTML]{C00000}{$\mathit{+2.44}$} & 12.01 & \textcolor[HTML]{C00000}{$\mathit{+3.80}$} & 52.79 & \textcolor[HTML]{C00000}{$\mathit{+3.23}$} & 7.39 & \textcolor[HTML]{C00000}{$\mathit{+0.05}$} & 21.72 & \textcolor[HTML]{C00000}{$\mathit{+2.38}$} & 12.52 & \textcolor[HTML]{0070C0}{$\mathit{-0.53}$} & 13.72 & \textcolor[HTML]{C00000}{$\mathit{+2.56}$} & 51.68 & \textcolor[HTML]{C00000}{$\mathit{+0.36}$} & 4.90 & \textcolor[HTML]{C00000}{$\mathit{+2.11}$} & 20.71 & \textcolor[HTML]{C00000}{$\mathit{+1.13}$} \\
VCD \citep{VCD} & 14.14 & \textcolor[HTML]{C00000}{$\mathit{+1.88}$} & 11.59 & \textcolor[HTML]{C00000}{$\mathit{+3.38}$} & 54.25 & \textcolor[HTML]{C00000}{$\mathit{+4.69}$} & 6.56 & \textcolor[HTML]{0070C0}{$\mathit{-0.78}$} & 21.64 & \textcolor[HTML]{C00000}{$\mathit{+2.30}$} & 12.30 & \textcolor[HTML]{0070C0}{$\mathit{-0.75}$} & 13.38 & \textcolor[HTML]{C00000}{$\mathit{+2.22}$} & 52.06 & \textcolor[HTML]{C00000}{$\mathit{+0.74}$} & 4.50 & \textcolor[HTML]{C00000}{$\mathit{+1.71}$} & 20.56 & \textcolor[HTML]{C00000}{$\mathit{+0.98}$} \\
\midrule
\multicolumn{21}{c}{\textit{\textbf{Multimodal RAG-based methods}}} \\
\midrule
MedDr \citep{meddr} & 16.45 & \textcolor[HTML]{C00000}{$\mathit{+4.19}$} & 13.50 & \textcolor[HTML]{C00000}{$\mathit{+5.29}$} & 60.94 & \textcolor[HTML]{C00000}{$\mathit{+11.38}$} & 18.10 & \textcolor[HTML]{C00000}{$\mathit{+10.76}$} & 27.25 & \textcolor[HTML]{C00000}{$\mathit{+7.91}$} & 15.72 & \textcolor[HTML]{C00000}{$\mathit{+2.67}$} & 16.77 & \textcolor[HTML]{C00000}{$\mathit{+5.61}$} & 57.01 & \textcolor[HTML]{C00000}{$\mathit{+5.69}$} & 7.69 & \textcolor[HTML]{C00000}{$\mathit{+4.90}$} & 24.30 & \textcolor[HTML]{C00000}{$\mathit{+4.72}$} \\
RULE \citep{rule} & 23.16 & \textcolor[HTML]{C00000}{$\mathit{+10.90}$} & 27.99 & \textcolor[HTML]{C00000}{$\mathit{+19.78}$} & 63.36 & \textcolor[HTML]{C00000}{$\mathit{+13.80}$} & 21.83 & \textcolor[HTML]{C00000}{$\mathit{+14.49}$} & 34.09 & \textcolor[HTML]{C00000}{$\mathit{+14.75}$} & 15.96 & \textcolor[HTML]{C00000}{$\mathit{+2.91}$} & 17.42 & \textcolor[HTML]{C00000}{$\mathit{+6.26}$} & 58.83 & \textcolor[HTML]{C00000}{$\mathit{+7.51}$} & 9.07 & \textcolor[HTML]{C00000}{$\mathit{+6.28}$} & 25.32 & \textcolor[HTML]{C00000}{$\mathit{+5.74}$} \\
MMed-RAG \cite{MMedRAG} & 25.59 & \textcolor[HTML]{C00000}{$\mathit{+13.33}$} & 32.43 & \textcolor[HTML]{C00000}{$\mathit{+24.22}$} & 64.84 & \textcolor[HTML]{C00000}{$\mathit{+15.28}$} & 18.70 & \textcolor[HTML]{C00000}{$\mathit{+11.36}$} & 35.39 & \textcolor[HTML]{C00000}{$\mathit{+16.05}$} & 12.34 & \textcolor[HTML]{0070C0}{$\mathit{-0.71}$} & 20.47 & \textcolor[HTML]{C00000}{$\mathit{+9.31}$} & 57.06 & \textcolor[HTML]{C00000}{$\mathit{+5.74}$} & 6.63 & \textcolor[HTML]{C00000}{$\mathit{+3.84}$} & 24.13 & \textcolor[HTML]{C00000}{$\mathit{+4.55}$} \\
\midrule
\multicolumn{21}{c}{\textit{\textbf{Agent-based methods}}} \\
\midrule
CXRAgent \citep{cxragent} & 8.95 & \textcolor[HTML]{0070C0}{$\mathit{-3.31}$} & 19.29 & \textcolor[HTML]{C00000}{$\mathit{+11.08}$} & 52.36 & \textcolor[HTML]{C00000}{$\mathit{+2.80}$} & 9.99 & \textcolor[HTML]{C00000}{$\mathit{+2.65}$} & 22.65 & \textcolor[HTML]{C00000}{$\mathit{+3.31}$} & 10.72 & \textcolor[HTML]{0070C0}{$\mathit{-2.33}$} & 21.77 & \textcolor[HTML]{C00000}{$\mathit{+10.61}$} & 54.60 & \textcolor[HTML]{C00000}{$\mathit{+3.28}$} & 9.32 & \textcolor[HTML]{C00000}{$\mathit{+6.53}$} & 24.10 & \textcolor[HTML]{C00000}{$\mathit{+4.52}$} \\
MedRAX\citep{medrax} & 9.81 & \textcolor[HTML]{0070C0}{$\mathit{-2.45}$} & 18.23 & \textcolor[HTML]{C00000}{$\mathit{+10.02}$} & 51.35 & \textcolor[HTML]{C00000}{$\mathit{+1.79}$} & 8.10 & \textcolor[HTML]{C00000}{$\mathit{+0.76}$} & 21.87 & \textcolor[HTML]{C00000}{$\mathit{+2.53}$} & 12.39 & \textcolor[HTML]{0070C0}{$\mathit{-0.66}$} & 13.44 & \textcolor[HTML]{C00000}{$\mathit{+2.28}$} & 52.51 & \textcolor[HTML]{C00000}{$\mathit{+1.19}$} & 4.93 & \textcolor[HTML]{C00000}{$\mathit{+2.14}$} & 20.82 & \textcolor[HTML]{C00000}{$\mathit{+1.24}$} \\
\rowcolor[HTML]{FCEFE6}
\textbf{Ours} & \textbf{27.36} & \textcolor[HTML]{C00000}{$\mathit{+15.10}$} & \textbf{36.30} & \textcolor[HTML]{C00000}{$\mathit{+28.09}$} & \textbf{68.86} & \textcolor[HTML]{C00000}{$\mathit{+19.30}$} & \textbf{26.43} & \textcolor[HTML]{C00000}{$\mathit{+19.09}$} & \textbf{39.74} & \textcolor[HTML]{C00000}{$\mathit{+20.40}$} & \textbf{17.96} & \textcolor[HTML]{C00000}{$\mathit{+4.91}$} & \textbf{25.50} & \textcolor[HTML]{C00000}{$\mathit{+14.34}$} & \textbf{61.34} & \textcolor[HTML]{C00000}{$\mathit{+10.02}$} & \textbf{10.46} & \textcolor[HTML]{C00000}{$\mathit{+7.67}$} & \textbf{28.82} & \textcolor[HTML]{C00000}{$\mathit{+9.24}$} \\
\bottomrule
\end{tabular}}
\end{table*}

\section{Experiments and Results}
\label{sec:experiments}

\subsection{Datasets}
We evaluate our method on two publicly available radiology report generation datasets, IU-Xray~\cite{iuxray} and MIMIC-CXR~\cite{mimic}. Both datasets contain medical images paired with corresponding radiology reports and serve as widely used benchmarks for evaluating report generation quality and clinical accuracy. For retrieval augmentation, we use a historical radiology report library that provides case-relevant clinical references for report generation. Details of the knowledge boundary rule library, retrieval report library, and evaluation datasets are provided in \textbf{Appendix~A}.

\subsection{Implementation Details}
We use LLaVA-Med-1.5 as the backbone for initial report generation and report revision in KBMAC, and GPT-4o-mini for task planning, candidate evaluation, logical review, and boundary review. We further employ GPT-4o-mini, deepseek-v4-flash, and gemini-3.5-flash-lite as expert agents for multi-expert consultation. The Knowledge Retrieval Module retrieves from a radiology report library and a self-constructed knowledge boundary rule library, retaining up to 100 report candidates and 30 rule candidates for further evaluation, with both score thresholds set to \(\tau_E=\tau_R=0.5\). The maximum number of rounds for logical review, boundary review, and multi-expert consultation is set to three for each stage.

\subsection{Metrics}
To comprehensively evaluate report generation performance, we employ four automatic metrics and four LLM-based clinical metrics. For automatic evaluation, ROUGE-L and METEOR measure lexical similarity, BERTScore assesses semantic similarity, and RadGraph evaluates clinical entity-relation consistency. For clinical evaluation, we employ Claude Sonnet 5.5 as an LLM judge to assess generated reports across four dimensions: Factual Accuracy (FA), Diagnostic Consistency (DC), Clinical Completeness (CC), and Clinical Evidence Grounding (CEG). All four dimensions are rated on a five-point scale, with higher scores indicating better clinical quality. Together, these metrics provide a comprehensive assessment of textual quality, clinical consistency, and reference-grounded reliability.

\subsection{Main Results}
\label{subsec:main_results}
\noindent\textbf{Comparison with Existing Methods.}
KBMAC demonstrates superior performance across both IU-Xray and MIMIC-CXR, consistently outperforming the LLaVA-Med-1.5 backbone and existing decoding-based, multimodal RAG-based, and agent-based baselines in overall performance. As shown in Table~\ref{tab:main_results}, compared with LLaVA-Med-1.5, our method improves the average scores by \textbf{20.40} and \textbf{9.24} points on the two datasets, respectively. Decoding-based methods, including Greedy, Beam Search, DoLa, OPERA, and VCD, achieve relatively limited improvements, whereas retrieval-based approaches such as MedDr, RULE, and MMed-RAG demonstrate stronger performance through external knowledge augmentation. Nevertheless, KBMAC surpasses the strongest RAG baselines by \textbf{4.35} and \textbf{3.50} points in average scores, respectively. Compared with the agent-based CXRAgent, our method further achieves gains of \textbf{17.09} and \textbf{4.72} points, highlighting the effectiveness of combining modality-specific knowledge boundary rules with clinically inspired multi-agent collaboration.
\begin{figure}[!t]
\centering
\includegraphics[width=\columnwidth]{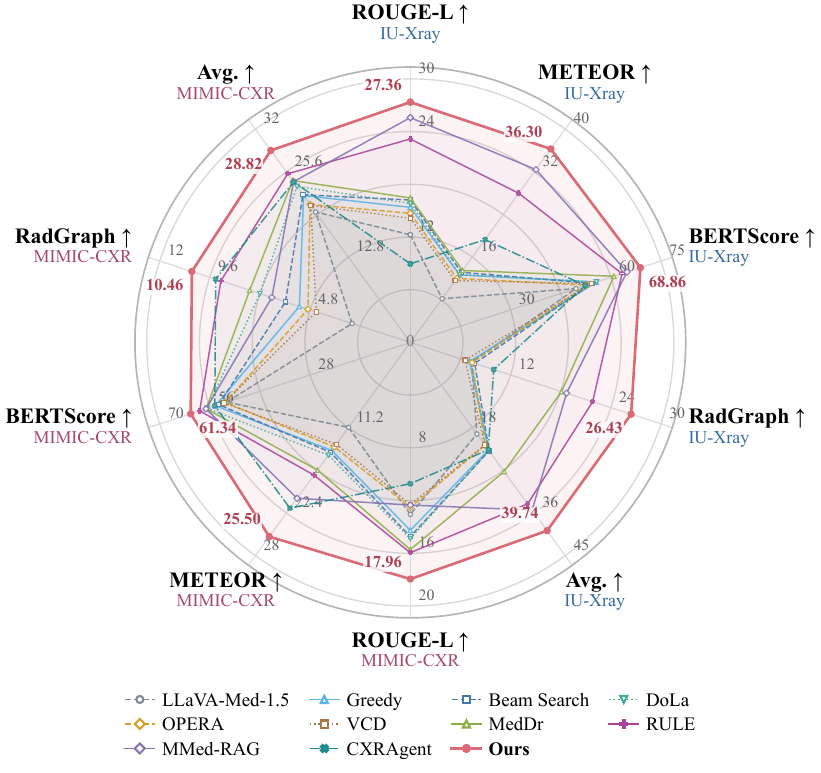}
\caption{\textbf{Radar view of main results.} Scores (\%) use independent zero-based dataset--metric scales; red labels denote Ours. Polygon area is not an aggregate score.}
\label{fig:main_results_radar}
\end{figure}
\begin{table*}[t]
\centering
\caption{\textbf{Comparison across backbone models.} $\Delta$ is the score difference from each corresponding backbone. Pale red marks + Ours; bold marks column-best scores. Metrics and $\Delta$ colors follow Table~\ref{tab:main_results}.}
\label{tab:backbone_comparison}
\footnotesize
\setlength{\tabcolsep}{1.5pt}
\renewcommand{\arraystretch}{1.18}
\resizebox{\textwidth}{!}{\begin{tabular}{@{}l|*{4}{rr|}rr|*{4}{rr|}rr@{}}
\toprule
\multirow{3}{*}{\textbf{Model / Method}} & \multicolumn{10}{c|}{\textbf{IU-Xray}} & \multicolumn{10}{c}{\textbf{MIMIC-CXR}} \\
\cmidrule(lr){2-11}\cmidrule(lr){12-21}
& \multicolumn{2}{c|}{ROUGE-L} & \multicolumn{2}{c|}{METEOR} & \multicolumn{2}{c|}{BERTScore} & \multicolumn{2}{c|}{RadGraph} & \multicolumn{2}{c|}{Avg.} & \multicolumn{2}{c|}{ROUGE-L} & \multicolumn{2}{c|}{METEOR} & \multicolumn{2}{c|}{BERTScore} & \multicolumn{2}{c|}{RadGraph} & \multicolumn{2}{c}{Avg.} \\
\cmidrule(lr){2-3}\cmidrule(lr){4-5}\cmidrule(lr){6-7}\cmidrule(lr){8-9}\cmidrule(lr){10-11}\cmidrule(lr){12-13}\cmidrule(lr){14-15}\cmidrule(lr){16-17}\cmidrule(lr){18-19}\cmidrule(lr){20-21}
& \multicolumn{1}{c}{Score} & \multicolumn{1}{c|}{$\Delta$} & \multicolumn{1}{c}{Score} & \multicolumn{1}{c|}{$\Delta$} & \multicolumn{1}{c}{Score} & \multicolumn{1}{c|}{$\Delta$} & \multicolumn{1}{c}{Score} & \multicolumn{1}{c|}{$\Delta$} & \multicolumn{1}{c}{Score} & \multicolumn{1}{c|}{$\Delta$} & \multicolumn{1}{c}{Score} & \multicolumn{1}{c|}{$\Delta$} & \multicolumn{1}{c}{Score} & \multicolumn{1}{c|}{$\Delta$} & \multicolumn{1}{c}{Score} & \multicolumn{1}{c|}{$\Delta$} & \multicolumn{1}{c}{Score} & \multicolumn{1}{c|}{$\Delta$} & \multicolumn{1}{c}{Score} & \multicolumn{1}{c}{$\Delta$} \\
\midrule
LLaVA-Med-1.5\citep{llava-med} & 12.26 & $\mathit{0.00}$ & 8.21 & $\mathit{0.00}$ & 49.56 & $\mathit{0.00}$ & 7.34 & $\mathit{0.00}$ & 19.34 & $\mathit{0.00}$ & 13.05 & $\mathit{0.00}$ & 11.16 & $\mathit{0.00}$ & 51.32 & $\mathit{0.00}$ & 2.79 & $\mathit{0.00}$ & 19.58 & $\mathit{0.00}$ \\
\rowcolor[HTML]{FCEFE6}
\quad\textbf{+ Ours} & \textbf{27.36} & \textcolor[HTML]{C00000}{$\mathit{+15.10}$} & 36.30 & \textcolor[HTML]{C00000}{$\mathit{+28.09}$} & \textbf{68.86} & \textcolor[HTML]{C00000}{$\mathit{+19.30}$} & \textbf{26.43} & \textcolor[HTML]{C00000}{$\mathit{+19.09}$} & \textbf{39.74} & \textcolor[HTML]{C00000}{$\mathit{+20.40}$} & 17.96 & \textcolor[HTML]{C00000}{$\mathit{+4.91}$} & 25.50 & \textcolor[HTML]{C00000}{$\mathit{+14.34}$} & 61.34 & \textcolor[HTML]{C00000}{$\mathit{+10.02}$} & \textbf{10.46} & \textcolor[HTML]{C00000}{$\mathit{+7.67}$} & 28.82 & \textcolor[HTML]{C00000}{$\mathit{+9.24}$} \\
\midrule
InternVL3-8B-Instruct \citep{internvl3}& 8.72 & $\mathit{0.00}$ & 19.19 & $\mathit{0.00}$ & 51.04 & $\mathit{0.00}$ & 10.84 & $\mathit{0.00}$ & 22.45 & $\mathit{0.00}$ & 10.93 & $\mathit{0.00}$ & 22.16 & $\mathit{0.00}$ & 54.42 & $\mathit{0.00}$ & 7.88 & $\mathit{0.00}$ & 23.85 & $\mathit{0.00}$ \\
\rowcolor[HTML]{FCEFE6}
\quad\textbf{+ Ours} & 18.62 & \textcolor[HTML]{C00000}{$\mathit{+9.90}$} & 35.12 & \textcolor[HTML]{C00000}{$\mathit{+15.93}$} & 63.88 & \textcolor[HTML]{C00000}{$\mathit{+12.84}$} & 17.07 & \textcolor[HTML]{C00000}{$\mathit{+6.23}$} & 33.67 & \textcolor[HTML]{C00000}{$\mathit{+11.22}$} & 18.08 & \textcolor[HTML]{C00000}{$\mathit{+7.15}$} & 28.86 & \textcolor[HTML]{C00000}{$\mathit{+6.70}$} & \textbf{62.18} & \textcolor[HTML]{C00000}{$\mathit{+7.76}$} & 10.16 & \textcolor[HTML]{C00000}{$\mathit{+2.28}$} & 29.82 & \textcolor[HTML]{C00000}{$\mathit{+5.97}$} \\
\midrule
Qwen3-VL-8B \citep{qwen3}& 10.21 & $\mathit{0.00}$ & 20.78 & $\mathit{0.00}$ & 51.68 & $\mathit{0.00}$ & 10.30 & $\mathit{0.00}$ & 23.24 & $\mathit{0.00}$ & 11.07 & $\mathit{0.00}$ & 22.21 & $\mathit{0.00}$ & 54.46 & $\mathit{0.00}$ & 7.72 & $\mathit{0.00}$ & 23.87 & $\mathit{0.00}$ \\
\rowcolor[HTML]{FCEFE6}
\quad\textbf{+ Ours} & 20.15 & \textcolor[HTML]{C00000}{$\mathit{+9.94}$} & 35.86 & \textcolor[HTML]{C00000}{$\mathit{+15.08}$} & 67.98 & \textcolor[HTML]{C00000}{$\mathit{+16.30}$} & 15.05 & \textcolor[HTML]{C00000}{$\mathit{+4.75}$} & 34.76 & \textcolor[HTML]{C00000}{$\mathit{+11.52}$} & 16.93 & \textcolor[HTML]{C00000}{$\mathit{+5.86}$} & \textbf{29.34} & \textcolor[HTML]{C00000}{$\mathit{+7.13}$} & 62.08 & \textcolor[HTML]{C00000}{$\mathit{+7.62}$} & 8.95 & \textcolor[HTML]{C00000}{$\mathit{+1.23}$} & 29.33 & \textcolor[HTML]{C00000}{$\mathit{+5.46}$} \\
\midrule
GPT-4o-mini & 10.18 & $\mathit{0.00}$ & 20.59 & $\mathit{0.00}$ & 51.50 & $\mathit{0.00}$ & 10.99 & $\mathit{0.00}$ & 23.32 & $\mathit{0.00}$ & 11.52 & $\mathit{0.00}$ & 20.98 & $\mathit{0.00}$ & 53.23 & $\mathit{0.00}$ & 7.95 & $\mathit{0.00}$ & 23.42 & $\mathit{0.00}$ \\
\rowcolor[HTML]{FCEFE6}
\quad\textbf{+ Ours} & 26.99 & \textcolor[HTML]{C00000}{$\mathit{+16.81}$} & \textbf{38.14} & \textcolor[HTML]{C00000}{$\mathit{+17.55}$} & 67.52 & \textcolor[HTML]{C00000}{$\mathit{+16.02}$} & 25.01 & \textcolor[HTML]{C00000}{$\mathit{+14.02}$} & 39.41 & \textcolor[HTML]{C00000}{$\mathit{+16.09}$} & \textbf{18.50} & \textcolor[HTML]{C00000}{$\mathit{+6.98}$} & 29.00 & \textcolor[HTML]{C00000}{$\mathit{+8.02}$} & 61.67 & \textcolor[HTML]{C00000}{$\mathit{+8.44}$} & 10.38 & \textcolor[HTML]{C00000}{$\mathit{+2.43}$} & \textbf{29.89} & \textcolor[HTML]{C00000}{$\mathit{+6.47}$} \\
\bottomrule
\end{tabular}}
\end{table*}

Figure~\ref{fig:main_results_radar} further visualizes the report generation performance of KBMAC against competing methods on IU-Xray and MIMIC-CXR. Our method demonstrates consistent advantages across ROUGE-L, METEOR, BERTScore, and RadGraph F1, achieving the highest overall scores on both datasets among the displayed methods. Particularly notable improvements in METEOR and RadGraph F1 highlight its effectiveness in enhancing textual quality and clinical entity-relation consistency. These results further support the benefits of combining modality-specific knowledge boundaries with clinically inspired multi-agent collaboration when interpreting chest radiographs.

\begin{table}[t]
\centering
\caption{\textbf{LLM-judge evaluation on IU-Xray.} Claude Sonnet 5.5 scores (1--5), averaged over matched cases per metric; bold marks the highest mean.}
\label{tab:llm_evaluation}
\small
\setlength{\tabcolsep}{4pt}
\renewcommand{\arraystretch}{1.12}
\begin{tabular*}{\columnwidth}{@{\extracolsep{\fill}}l*{4}{r}@{}}
\toprule
Method & \shortstack{Fact.\\Acc.$\uparrow$} & \shortstack{Diag.\\Cons.$\uparrow$} & \shortstack{Clin.\\Comp.$\uparrow$} & \shortstack{Evid.\\Ground.$\uparrow$} \\
\midrule
LLaVA-Med-1.5\citep{llava-med} & 1.669 & 3.168 & 1.532 & 1.617 \\
MedDr\citep{meddr} & 3.737 & 4.528 & 3.425 & 3.730 \\
RULE \citep{rule}& 3.875 & 4.619 & 3.514 & 3.912 \\
DoLa \citep{DoLa}& 1.131 & 3.070 & 1.208 & 1.136 \\
MMed-RAG \citep{MMedRAG}& 3.815 & 4.506 & 3.742 & 3.786 \\
\noalign{\begingroup\color[HTML]{FCEFE6}\hrule height\dimexpr\ht\csname @arstrutbox\endcsname+\dp\csname @arstrutbox\endcsname\relax\vskip-\dimexpr\ht\csname @arstrutbox\endcsname+\dp\csname @arstrutbox\endcsname\relax\endgroup}
\textbf{Ours} & \textbf{4.134} & \textbf{4.791} & \textbf{3.985} & \textbf{4.122} \\
\bottomrule
\end{tabular*}
\end{table}

\noindent\textbf{Generalization Across Backbone Models.}
To evaluate the generalizability of KBMAC, we integrate our framework with four different backbone models, including LLaVA-Med-1.5, InternVL3-8B-Instruct, Qwen3-VL-8B, and GPT-4o-mini. As shown in Table~\ref{tab:backbone_comparison}, KBMAC consistently improves all four evaluation metrics across both datasets, demonstrating its effectiveness across diverse model architectures. On IU-Xray, the average scores increase by \textbf{20.40}, \textbf{11.22}, \textbf{11.52}, and \textbf{16.09} points for the four backbones, respectively. Similar improvements are observed on MIMIC-CXR, with corresponding gains of \textbf{9.24}, \textbf{5.97}, \textbf{5.46}, and \textbf{6.47} points. Notably, LLaVA-Med-1.5 achieves the highest average score of \textbf{39.74} on IU-Xray, while GPT-4o-mini reaches \textbf{29.89} on MIMIC-CXR after incorporating our framework. Although the original backbones exhibit different performance levels, the consistent improvements suggest that the proposed framework can effectively complement their existing capabilities through external clinical evidence and collaborative verification. Moreover, the improvements observed with both medical-specific and general-purpose vision-language models indicate that the benefits of KBMAC are not restricted to a particular model family. On MIMIC-CXR, the enhanced models achieve relatively close average scores ranging from 28.82 to 29.89, suggesting improved robustness across backbone choices. Overall, these findings highlight the adaptability of modality-specific knowledge boundaries and clinically inspired multi-agent collaboration across different backbone architectures and clinical datasets.

\subsection{Case Study}
\label{subsec:case_study}

\begin{figure*}[t]
\centering
\includegraphics[width=\textwidth]{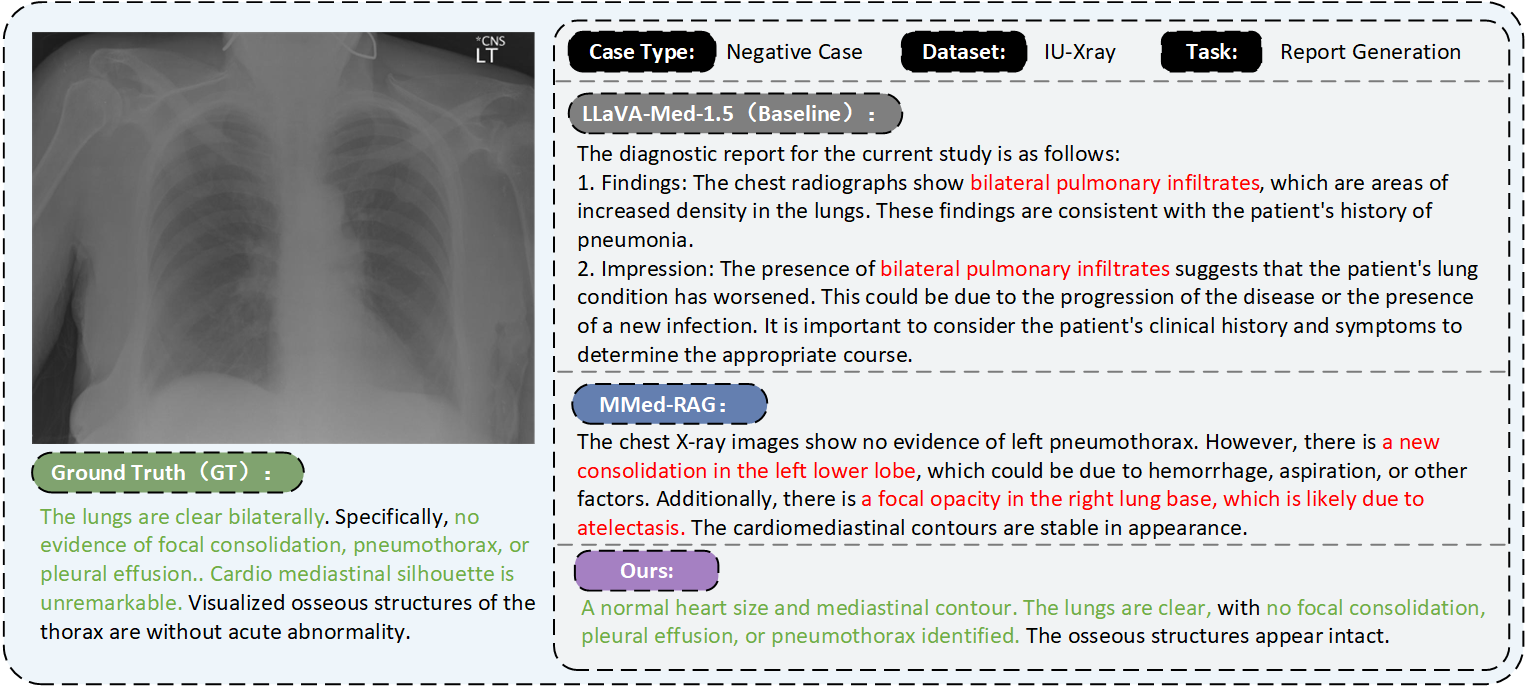}
\caption{Case study of KBMAC on medical report generation.Red denotes model-generated hallucinations, while green indicate ground-truth-consistent findings.}
\label{fig:case_study}
\end{figure*}

Figure~\ref{fig:case_study} presents a qualitative comparison of LLaVA-Med-1.5, MMed-RAG, and our framework on a negative case from IU-Xray. The ground-truth report describes clear lungs, an unremarkable cardiomediastinal silhouette, and no acute osseous abnormality. The LLaVA-Med-1.5 baseline incorrectly reports bilateral pulmonary infiltrates and links them to pneumonia and disease progression. MMed-RAG also introduces false-positive findings, including left lower lobe consolidation and a right basal focal opacity interpreted as likely atelectasis. These descriptions conflict with the normal pulmonary findings documented in the ground truth. Our framework correctly reports clear lungs with no focal consolidation, pleural effusion, or pneumothorax, while preserving the normal heart size, mediastinal contour, and osseous findings. This case demonstrates the superiority of our framework. Additional qualitative examples are provided in \textbf{Appendix~C}.

\subsection{LLM-based Clinical Evaluation}

To assess clinical report quality, we employ Claude Sonnet 5.5 as an LLM judge using a unified, model-blinded evaluation protocol. Four dimensions are considered: Factual Accuracy (FA) for clinical correctness, Diagnostic Consistency (DC) for coherence between findings and conclusions, Clinical Completeness (CC) for coverage of significant findings, and Clinical Evidence Grounding (CEG) for reference-supported claims. Each dimension is scored on a five-point scale, with higher scores indicating better performance. Detailed scoring rubrics, the LLM-judge prompt, and the evaluation protocol are provided in \textbf{Appendix~D}.

As shown in Table~\ref{tab:llm_evaluation}, KBMAC achieves the best performance across all four dimensions, with FA, DC, CC, and CEG scores of 4.134, 4.791, 3.985, and 4.122, respectively. Compared with the strongest competing methods, these results represent improvements of 0.259, 0.172, 0.243, and 0.210 points, respectively. These improvements demonstrate the effectiveness of combining modality-specific knowledge boundaries with clinically inspired multi-agent collaboration in enhancing factual accuracy, diagnostic coherence, clinical completeness, and reference-grounded report quality on the IU-Xray cases.

\subsection{Ablation Study}
\label{subsec:ablation}

To investigate the contributions of individual components, we conduct ablation experiments on the IU-Xray dataset using the same LLaVA-Med backbone. As shown in Table~\ref{tab:ablation}, incorporating the Multi-Agent System (MAS) substantially improves report generation performance, increasing the average score from 19.34 to 38.39. Specifically, ROUGE-L, METEOR, BERTScore, and RadGraph F1 improve by 13.39, 26.84, 18.42, and 17.53 points, respectively. These substantial gains suggest that clinically inspired multi-agent collaboration facilitates more comprehensive report generation through specialist interpretation, evidence consultation, logical verification, and iterative refinement. However, collaborative reasoning alone does not explicitly constrain diagnostic conclusions within modality-specific capabilities. Further introducing Modality-Specific Knowledge Boundaries (MSKB) consistently improves all four metrics, with gains of 1.71 in ROUGE-L, 1.25 in METEOR, 0.88 in BERTScore, and 1.56 in RadGraph F1, raising the average score to 39.74. Notably, the improvement in RadGraph F1 suggests that explicit diagnostic boundary guidance complements multi-agent reasoning by improving clinical entity-relation consistency, rather than merely enhancing textual similarity. Although MAS contributes the majority of the overall performance gain, MSKB provides additional improvements across all metrics. These findings demonstrate the complementary roles of clinically inspired multi-agent collaboration and modality-specific diagnostic constraints in enhancing medical report generation.

\begin{table}[t]
\centering
\caption{\textbf{Component ablation on IU-Xray.} LLaVA-Med backbone; check marks indicate enabled MAS/MSKB modules. Metrics follow Table~\ref{tab:main_results}; bold marks column maxima.}
\label{tab:ablation}
\footnotesize
\setlength{\tabcolsep}{1.5pt}
\renewcommand{\arraystretch}{1.12}
\begin{tabular*}{\columnwidth}{@{\extracolsep{\fill}}cc*{5}{r}@{}}
\toprule
\multicolumn{2}{c}{Modules} & \multicolumn{5}{c}{IU-Xray} \\
\cmidrule(lr){1-2}\cmidrule(lr){3-7}
MAS & MSKB & ROUGE-L & METEOR & \shortstack{BERT\\Score} & RadGraph & Avg. \\
\midrule
-- & -- & 12.26 & 8.21 & 49.56 & 7.34 & 19.34 \\
\ding{51} & -- & 25.65 & 35.05 & 67.98 & 24.87 & 38.39 \\
\noalign{\begingroup\color[HTML]{FCEFE6}\hrule height\dimexpr\ht\csname @arstrutbox\endcsname+\dp\csname @arstrutbox\endcsname\relax\vskip-\dimexpr\ht\csname @arstrutbox\endcsname+\dp\csname @arstrutbox\endcsname\relax\endgroup}
\ding{51} & \ding{51} & \textbf{27.36} & \textbf{36.30} & \textbf{68.86} & \textbf{26.43} & \textbf{39.74} \\
\bottomrule
\end{tabular*}
\end{table}

\begingroup
\section{Conclusion}
We presented KBMAC, a modality-specific knowledge boundary-guided multi-agent framework that emulates clinical reporting workflows for reliable medical report generation. KBMAC introduces Modality-Specific Knowledge Boundary Rules to explicitly constrain imaging observations and diagnostic inferences according to modality-specific capabilities. We further developed a Clinically Inspired Multi-Agent Reporting and Consultation mechanism that integrates specialist interpretation, evidence consultation, logical and boundary verification, and iterative refinement through multi-expert consultation. Experiments on IU-Xray and MIMIC-CXR demonstrate that KBMAC consistently improves overall report generation performance, with further evaluations confirming its adaptability across different backbone models. Ablation studies and LLM-based clinical assessments further support the effectiveness of the proposed framework. These results highlight the potential of combining explicit diagnostic boundaries with clinically inspired multi-agent collaboration to mitigate unsupported diagnostic inferences and improve the reliability of medical report generation.

\section{Limitations}

Although KBMAC achieves improvements on IU-Xray and MIMIC-CXR, some aspects merit investigation. The knowledge-boundary rule library is constructed from clinical guidelines, expert consensus, and literature. Work could explore efficient updating and expansion of rules as medical knowledge and reporting practices evolve. The multi-agent workflow involves retrieval, verification, and consultation, potentially adding inference overhead. Investigating adaptive agent selection and stopping strategies could improve efficiency while preserving collaborative review.
\par\endgroup

\section*{LLM Usage Statement}
Large Language Models (LLMs) were used to assist with language polishing, including grammar correction, terminology consistency, sentence restructuring, and improvements to manuscript clarity, readability, and overall presentation, as well as code implementation and debugging. The authors reviewed, verified, and revised all AI-assisted content and code. They take full responsibility for the paper, including its scientific content and results.

\clearpage
\begingroup
\makeatletter
\patchcmd{\@addviper}{\unvbox\hold@viper\cuted@@tempbox@var}
  {\unvbox\hold@viper\unvbox\cuted@@tempbox@var}{}{}
\makeatother
\pdfstringdefDisableCommands{\def\thepage{supp.\arabic{page}}}
\setcounter{page}{1}
\maketitlesupplementary
\appendix
\setcounter{section}{0}
\setcounter{table}{0}
\renewcommand{\thetable}{\thesection\arabic{table}}
\renewcommand{\theHtable}{supp.\thesection.\arabic{table}}
\raggedbottom
\setlength{\intextsep}{0pt}
\providecommand{\arraybackslash}{\let\\\tabularnewline}
\captionsetup[table]{font=small,position=top,skip=3pt}
\captionsetup[figure]{font=small,position=bottom,skip=3pt}
\section{Datasets}
\label{sec:supp_datasets}
\subsection{Knowledge-Boundary Rules}
\label{sec:supp_rules}

We construct the Modality-Specific Knowledge Boundary Rules by collecting medical guidelines, expert consensus statements, and research articles relevant to radiological imaging from the official websites of the American College of Radiology (ACR), the European Society of Cardiology (ESC), and The Journal of Practical Medicine, among others. We also use literature search platforms such as PubMed to retrieve related materials and locate their original publication pages. The dataset organizes medical knowledge according to the assessment capabilities of radiological examinations and the extent to which imaging findings support diagnostic conclusions, providing a structured basis for report generation and knowledge-boundary review.

Table~\ref{tab:supp_rule_format} presents an excerpt of the JSON format used by the knowledge-boundary rule dataset. \textrm{KnowledgeBoundary} defines the examination scope and interpretation semantics, and \textrm{Organs} organizes imaging findings and diagnostic rules by anatomical entity. Angle brackets indicate the content to be supplied at the corresponding positions.

This representation encodes radiological knowledge boundaries through finding assessability, diagnostic support relationships, and evidence links. Table~\ref{tab:supp_boundary_fields} explains key fields under \textrm{KnowledgeBoundary}, and Table~\ref{tab:supp_organ_fields} explains key fields under \textrm{Organs} and relevant enumeration values. String arrays store multiple items, and Boolean values indicate whether the corresponding semantics or recommendations are enabled.

Table~\ref{tab:supp_rule_example} presents an example from the knowledge-boundary rule dataset.

\subsection{Report Retrieval Dataset}
\label{sec:supp_report_corpus}
The historical case repository comprises a total of 4,034 image--report pairs, including 1,034 pairs from IU-Xray and 3,000 pairs from MIMIC-CXR. Each record contains a report identifier, radiology report, and associated examination image paths, preserving the imaging findings, diagnostic statements, and clinical descriptions of the original report. This repository serves exclusively as an external knowledge source for historical case retrieval during inference, without requiring additional model training or parameter updates.

\newpage
\begin{table}[!ht]
\centering
\begingroup
\caption{An excerpt of the JSON format used by the knowledge-boundary rule dataset.}
\label{tab:supp_rule_format}
\setlength{\fboxsep}{4pt}
\setlength{\fboxrule}{0.5pt}
\fcolorbox{black}{black!5}{\begin{minipage}{\dimexpr\linewidth-2\fboxsep-2\fboxrule\relax}
{\footnotesize\textbf{Knowledge Boundary Rules JSON Format}\par}\smallskip
\fontencoding{T1}\footnotesize\raggedright
\setlength{\parindent}{0pt}
\setlength{\parskip}{0pt}
\{\strut\par
\hspace*{0.64em}\textquotedbl{}Knowledge\allowbreak{}Boundary\textquotedbl{}: \{\strut\par
\hspace*{1.28em}\textquotedbl{}Modality\textquotedbl{}: \textquotedbl{}\textless{}Imaging modality\textgreater{}\textquotedbl{},\strut\par
\hspace*{1.28em}\textquotedbl{}Technique\textquotedbl{}: \textquotedbl{}\textless{}Examination technique\textgreater{}\textquotedbl{},\strut\par
\hspace*{1.28em}\textquotedbl{}Scan\allowbreak{}Region\textquotedbl{}: \textquotedbl{}\textless{}Scan region\textgreater{}\textquotedbl{},\strut\par
\hspace*{1.28em}\textquotedbl{}Boundary\allowbreak{}Semantics\textquotedbl{}: \{\strut\par
\hspace*{1.92em}\textquotedbl{}Unlisted\allowbreak{}Knowledge\allowbreak{}Status\textquotedbl{}: \textquotedbl{}Unknown\textquotedbl{},\strut\par
\hspace*{1.92em}\textquotedbl{}Rule\allowbreak{}Does\allowbreak{}Not\allowbreak{}Assert\allowbreak{}Case\allowbreak{}Presence\textquotedbl{}: true,\strut\par
\hspace*{1.92em}\textquotedbl{}Finding\allowbreak{}Does\allowbreak{}Not\allowbreak{}Automatically\allowbreak{}Establish\allowbreak{}Disease\textquotedbl{}: true,\strut\par
\hspace*{1.92em}\textquotedbl{}Combination\allowbreak{}Rule\allowbreak{}Must\allowbreak{}Be\allowbreak{}Explicitly\allowbreak{}Supported\allowbreak{}By\allowbreak{}Source\textquotedbl{}: true,\strut\par
\hspace*{1.92em}\textquotedbl{}Note\textquotedbl{}: \textquotedbl{}\textless{}Boundary semantics description\textgreater{}\textquotedbl{}\strut\par
\hspace*{1.28em}\}\strut\par
\hspace*{0.64em}\},\strut\par
\hspace*{0.64em}\textquotedbl{}Organs\textquotedbl{}: [\{\strut\par
\hspace*{1.28em}\textquotedbl{}Organ\allowbreak{}ID\textquotedbl{}: \textquotedbl{}\textless{}Anatomical entity ID\textgreater{}\textquotedbl{},\strut\par
\hspace*{1.28em}\textquotedbl{}Organ\allowbreak{}Name\textquotedbl{}: \textquotedbl{}\textless{}English name\textgreater{}\textquotedbl{},\strut\par
\hspace*{1.28em}\textquotedbl{}Findings\textquotedbl{}: [\{\strut\par
\hspace*{1.92em}\textquotedbl{}Finding\allowbreak{}ID\textquotedbl{}: \textquotedbl{}\textless{}Finding ID\textgreater{}\textquotedbl{},\strut\par
\hspace*{1.92em}\textquotedbl{}Finding\textquotedbl{}: \textquotedbl{}\textless{}English finding name\textgreater{}\textquotedbl{},\strut\par
\hspace*{1.92em}\textquotedbl{}Assessability\textquotedbl{}: \textquotedbl{}\textless{}Assessability level\textgreater{}\textquotedbl{},\strut\par
\hspace*{1.92em}\textquotedbl{}Description\allowbreak{}Capability\textquotedbl{}: [\textquotedbl{}\textless{}Descriptive attribute\textgreater{}\textquotedbl{}],\strut\par
\hspace*{1.92em}\textquotedbl{}Evidence\allowbreak{}Refs\textquotedbl{}: [\textquotedbl{}\textless{}Source ID\textgreater{}\textquotedbl{}]\strut\par
\hspace*{1.28em}\}],\strut\par
\hspace*{1.28em}\textquotedbl{}Diagnostic\allowbreak{}Rules\textquotedbl{}: [\{\strut\par
\hspace*{1.92em}\textquotedbl{}Disease\allowbreak{}ID\textquotedbl{}: \textquotedbl{}\textless{}Diagnostic target ID\textgreater{}\textquotedbl{},\strut\par
\hspace*{1.92em}\textquotedbl{}Disease\textquotedbl{}: \textquotedbl{}\textless{}English diagnosis name\textgreater{}\textquotedbl{},\strut\par
\hspace*{1.92em}\textquotedbl{}Finding\allowbreak{}Evidence\textquotedbl{}: \{\strut\par
\hspace*{2.56em}\textquotedbl{}Strongly\allowbreak{}Supportive\textquotedbl{}: [\textquotedbl{}\textless{}Finding name\textgreater{}\textquotedbl{}],\strut\par
\hspace*{2.56em}\textquotedbl{}Supportive\textquotedbl{}: [\textquotedbl{}\textless{}Finding name\textgreater{}\textquotedbl{}],\strut\par
\hspace*{2.56em}\textquotedbl{}Associated\textquotedbl{}: [\textquotedbl{}\textless{}Finding name\textgreater{}\textquotedbl{}]\strut\par
\hspace*{1.92em}\},\strut\par
\hspace*{1.92em}\textquotedbl{}Combination\allowbreak{}Rules\textquotedbl{}: [],\strut\par
\hspace*{1.92em}\textquotedbl{}Diagnostic\allowbreak{}Capability\textquotedbl{}: \textquotedbl{}\textless{}Diagnostic support level\textgreater{}\textquotedbl{},\strut\par
\hspace*{1.92em}\textquotedbl{}Allowed\allowbreak{}Conclusions\textquotedbl{}: [\textquotedbl{}\textless{}Source-supported conclusion\textgreater{}\textquotedbl{}],\strut\par
\hspace*{1.92em}\textquotedbl{}Disallowed\allowbreak{}Conclusions\textquotedbl{}: [\textquotedbl{}\textless{}Conclusion beyond source support\textgreater{}\textquotedbl{}],\strut\par
\hspace*{1.92em}\textquotedbl{}Further\allowbreak{}Confirmation\textquotedbl{}: \{\strut\par
\hspace*{2.56em}\textquotedbl{}Required\textquotedbl{}: null,\strut\par
\hspace*{2.56em}\textquotedbl{}Recommended\textquotedbl{}: true,\strut\par
\hspace*{2.56em}\textquotedbl{}Preferred\allowbreak{}Examinations\textquotedbl{}: [\textquotedbl{}\textless{}Further confirmation method\textgreater{}\textquotedbl{}]\strut\par
\hspace*{1.92em}\},\strut\par
\hspace*{1.92em}\textquotedbl{}Evidence\allowbreak{}Refs\textquotedbl{}: [\textquotedbl{}\textless{}Source ID\textgreater{}\textquotedbl{}]\strut\par
\hspace*{1.28em}\}]\strut\par
\hspace*{0.64em}\}]\strut\par
\}\strut\par
\end{minipage}}
\endgroup
\end{table}

\newpage

All records from both datasets are integrated into a unified historical case repository in JSON format. The historical reports provide clinically relevant references for specialist interpretation and report generation, while the associated image information ensures case-level traceability. Through case-based retrieval, the multi-agent framework incorporates relevant medical terminology, imaging findings, and diagnostic expressions to support evidence-informed report generation.

\subsection{Evaluation Datasets}
\label{sec:supp_evaluation_data}
We evaluate the radiology report generation capability of our framework on IU-Xray and MIMIC-CXR, comprising 590 and 700 evaluation cases, respectively. IU-Xray originates from the Indiana University hospital network and provides paired radiology images and reports through the Open-i platform of the U.S. National Library of Medicine. MIMIC-CXR comprises clinical radiological examinations from Beth Israel Deaconess Medical Center and is distributed through PhysioNet, providing de-identified images and their corresponding free-text reports. Both datasets serve as benchmarks for evaluating medical image interpretation and radiology report generation.

Each evaluation sample consists of medical images and a corresponding reference report. Given the images and task instruction, the framework generates a radiology report for offline comparison with the reference. IU-Xray and MIMIC-CXR retain their respective task prompts and report structures to evaluate performance across different data distributions. The historical case repository serves exclusively as an external retrieval resource, without additional model training or parameter updates. To prevent data leakage, the repository and evaluation datasets contain no overlapping samples. Generated reports are evaluated in terms of textual quality, clinical accuracy, and diagnostic consistency.

\par\smallskip\begin{table}[!ht]
\centering
\begingroup
\caption{Key fields under KnowledgeBoundary.}
\label{tab:supp_boundary_fields}
\footnotesize
\setlength{\tabcolsep}{3pt}
\renewcommand{\arraystretch}{1.08}
\begin{tabular}{@{}p{0.29\columnwidth}p{0.28\columnwidth}p{\dimexpr0.43\columnwidth-12pt\relax}@{}}
\toprule
\textbf{Field} & \textbf{Values / Content} & \textbf{Meaning} \\
\midrule
\raggedright\arraybackslash Unlisted\allowbreak{}Knowledge\allowbreak{}Status & \raggedright\arraybackslash Unknown & \raggedright\arraybackslash Assigns an unknown status to knowledge outside rule coverage. \\[2pt]
\raggedright\arraybackslash Rule\allowbreak{}Does\allowbreak{}Not\allowbreak{}Assert\allowbreak{}Case\allowbreak{}Presence & \raggedright\arraybackslash Boolean; true & \raggedright\arraybackslash Indicates that rules describe examination capabilities and that patient findings are determined from current images. \\[2pt]
\raggedright\arraybackslash Finding\allowbreak{}Does\allowbreak{}Not\allowbreak{}Automatically\allowbreak{}Establish\allowbreak{}Disease & \raggedright\arraybackslash Boolean; true & \raggedright\arraybackslash Indicates that an inference from a finding to a diagnosis requires a corresponding support relationship. \\[2pt]
\raggedright\arraybackslash Combination\allowbreak{}Rule\allowbreak{}Must\allowbreak{}Be\allowbreak{}Explicitly\allowbreak{}Supported\allowbreak{}By\allowbreak{}Source & \raggedright\arraybackslash Boolean; true & \raggedright\arraybackslash Indicates that combination rules use relationships explicitly supported by their sources. \\[2pt]
\bottomrule
\end{tabular}
\endgroup
\end{table}

\newpage
\par\smallskip\begin{table}[!ht]
\centering
\begingroup
\caption{Key fields under Organs and relevant category values.}
\label{tab:supp_organ_fields}
\footnotesize
\setlength{\tabcolsep}{3pt}
\renewcommand{\arraystretch}{1.08}
\begin{tabular}{@{}p{0.29\columnwidth}p{0.28\columnwidth}p{\dimexpr0.43\columnwidth-12pt\relax}@{}}
\toprule
\textbf{Field} & \textbf{Values / Content} & \textbf{Meaning} \\
\midrule
\raggedright\arraybackslash Assessability & \raggedright\arraybackslash Supported; Limited; Not\allowbreak{}Assessable & \raggedright\arraybackslash Denotes assessable, assessable with limitations, and beyond assessment capability, respectively. \\[2pt]
\raggedright\arraybackslash Description\allowbreak{}Capability & \raggedright\arraybackslash Array of strings: presence; approximate location; laterality; etc. & \raggedright\arraybackslash Records descriptive attributes such as presence, approximate location, and laterality. \\[2pt]
\raggedright\arraybackslash Evidence\allowbreak{}Refs & \raggedright\arraybackslash Array of strings: Source\allowbreak{}ID & \raggedright\arraybackslash Links the entry to its supporting evidence sources. \\[2pt]
\raggedright\arraybackslash Finding\allowbreak{}Evidence & \raggedright\arraybackslash Strongly\allowbreak{}Supportive; Supportive; Associated & \raggedright\arraybackslash Groups findings by strongly supportive, supportive, and associative relationships with the diagnostic target, respectively. \\[2pt]
\raggedright\arraybackslash Combination\allowbreak{}Rules & \raggedright\arraybackslash Array; [] for an empty array & \raggedright\arraybackslash Records finding-combination rules explicitly supported by the source. \\[2pt]
\raggedright\arraybackslash Diagnostic\allowbreak{}Capability & \raggedright\arraybackslash Supported; Suggestive; Requires\allowbreak{}Confirmation; Not\allowbreak{}Reliably\allowbreak{}Assessable & \raggedright\arraybackslash Denotes diagnostic support, suggestive support, a need for further confirmation, and assessment beyond the reliable capability range, respectively. \\[2pt]
\raggedright\arraybackslash Allowed\allowbreak{}Conclusions & \raggedright\arraybackslash Array of strings: conclusion statements & \raggedright\arraybackslash Specifies conclusion statements consistent with the degree of source support. \\[2pt]
\raggedright\arraybackslash Disallowed\allowbreak{}Conclusions & \raggedright\arraybackslash Array of strings: out-of-scope conclusions & \raggedright\arraybackslash Records conclusions beyond source support for matching during boundary review. \\[2pt]
\raggedright\arraybackslash Further\allowbreak{}Confirmation & \raggedright\arraybackslash Required; Recommended; Preferred\allowbreak{}Examinations & \raggedright\arraybackslash Records whether confirmation is required or recommended and lists preferred methods. Required accepts true, false, or null; null retains an undetermined status. \\[2pt]
\raggedright\arraybackslash Combination\allowbreak{}Logic (value convention) & \raggedright\arraybackslash SINGLE; AND; ANY & \raggedright\arraybackslash Denotes a single-item relationship, a joint relationship, and satisfaction by any item, respectively. \\[2pt]
\raggedright\arraybackslash Diagnostic\allowbreak{}Contribution (value convention) & \raggedright\arraybackslash Strong\allowbreak{}Support; Support; Weak\allowbreak{}Support & \raggedright\arraybackslash Denotes strong support, support, and weak support, respectively. \\[2pt]
\bottomrule
\end{tabular}
\endgroup
\end{table}

\setcounter{dbltopnumber}{10}
\renewcommand{\dbltopfraction}{0.99}
\setlength{\dbltextfloatsep}{5pt}
\setlength{\dblfloatsep}{5pt}
\makeatletter
\setlength{\@dblfptop}{0pt}
\setlength{\@dblfpsep}{5pt}
\setlength{\@dblfpbot}{0pt plus 1fil}
\makeatother
\newcounter{supppanelstartpage}
\setlength{\stripsep}{0pt}
\clearpage
\par\nolinenumbers
\setcounter{supppanelstartpage}{\value{page}}
\begin{strip}
\setlength{\columnwidth}{\textwidth}
\ifvmode\nointerlineskip\fi\noindent\unskip\begin{minipage}[t]{\textwidth}\begin{table}[H]
\centering
\caption{A JSON example from the knowledge-boundary rule dataset.}
\label{tab:supp_rule_example}
\setlength{\fboxsep}{4pt}
\setlength{\fboxrule}{0.5pt}
\fcolorbox{black}{black!5}{\begin{minipage}{\dimexpr\linewidth-2\fboxsep-2\fboxrule\relax}
{\footnotesize\textbf{Knowledge Boundary Rules JSON Example}\par}\smallskip
\begin{minipage}[t]{0.485\linewidth}
\fontencoding{T1}\footnotesize\raggedright
\setlength{\parindent}{0pt}
\setlength{\parskip}{0pt}
\{\strut\par
\hspace*{0.64em}\textquotedbl{}Knowledge\allowbreak{}Boundary\textquotedbl{}: \{\strut\par
\hspace*{1.28em}\textquotedbl{}Modality\textquotedbl{}: \textquotedbl{}X-ray\textquotedbl{},\strut\par
\hspace*{1.28em}\textquotedbl{}Technique\textquotedbl{}: \textquotedbl{}Chest radiography\textquotedbl{},\strut\par
\hspace*{1.28em}\textquotedbl{}Scan\allowbreak{}Region\textquotedbl{}: \textquotedbl{}Chest\textquotedbl{},\strut\par
\hspace*{1.28em}\textquotedbl{}Boundary\allowbreak{}Semantics\textquotedbl{}: \{\strut\par
\hspace*{1.92em}\textquotedbl{}Unlisted\allowbreak{}Knowledge\allowbreak{}Status\textquotedbl{}: \textquotedbl{}Unknown\textquotedbl{},\strut\par
\hspace*{1.92em}\textquotedbl{}Rule\allowbreak{}Does\allowbreak{}Not\allowbreak{}Assert\allowbreak{}Case\allowbreak{}Presence\textquotedbl{}: true,\strut\par
\hspace*{1.92em}\textquotedbl{}Finding\allowbreak{}Does\allowbreak{}Not\allowbreak{}Automatically\allowbreak{}Establish\allowbreak{}Disease\textquotedbl{}: true,\strut\par
\hspace*{1.92em}\textquotedbl{}Combination\allowbreak{}Rule\allowbreak{}Must\allowbreak{}Be\allowbreak{}Explicitly\allowbreak{}Supported\allowbreak{}By\allowbreak{}Source\textquotedbl{}: true,\strut\par
\hspace*{1.92em}\textquotedbl{}Note\textquotedbl{}: \textquotedbl{}This knowledge base describes findings assessable on chest radiography and the degree to which those findings support diseases. It does not assert that a finding or disease is present in a particular case.\textquotedbl{}\strut\par
\hspace*{1.28em}\}\strut\par
\hspace*{0.64em}\},\strut\par
\end{minipage}\hfill
\begin{minipage}[t]{0.485\linewidth}
\fontencoding{T1}\footnotesize\raggedright
\setlength{\parindent}{0pt}
\setlength{\parskip}{0pt}
\hspace*{0.64em}\textquotedbl{}Organs\textquotedbl{}: [\{\strut\par
\hspace*{1.28em}\textquotedbl{}Organ\allowbreak{}ID\textquotedbl{}: \textquotedbl{}HEART\textquotedbl{}, \textquotedbl{}Organ\allowbreak{}Name\textquotedbl{}: \textquotedbl{}Heart\textquotedbl{},\strut\par
\hspace*{1.28em}\textquotedbl{}Findings\textquotedbl{}: [\{\strut\par
\hspace*{1.92em}\textquotedbl{}Finding\allowbreak{}ID\textquotedbl{}: \textquotedbl{}HEART\_F003\textquotedbl{}, \textquotedbl{}Finding\textquotedbl{}: \textquotedbl{}Left atrial enlargement\textquotedbl{},\strut\par
\hspace*{1.92em}\textquotedbl{}Assessability\textquotedbl{}: \textquotedbl{}Limited\textquotedbl{}, \textquotedbl{}Description\allowbreak{}Capability\textquotedbl{}: [\textquotedbl{}presence\textquotedbl{}],\strut\par
\hspace*{1.92em}\textquotedbl{}Evidence\allowbreak{}Refs\textquotedbl{}: [\textquotedbl{}SRC015\textquotedbl{}]\strut\par
\hspace*{1.28em}\}],\strut\par
\hspace*{1.28em}\textquotedbl{}Diagnostic\allowbreak{}Rules\textquotedbl{}: [\{\strut\par
\hspace*{1.92em}\textquotedbl{}Disease\allowbreak{}ID\textquotedbl{}: \textquotedbl{}HEART\_D005\textquotedbl{}, \textquotedbl{}Disease\textquotedbl{}: \textquotedbl{}Mitral stenosis\textquotedbl{},\strut\par
\hspace*{1.92em}\textquotedbl{}Finding\allowbreak{}Evidence\textquotedbl{}: \{\textquotedbl{}Supportive\textquotedbl{}: [\textquotedbl{}Left atrial enlargement\textquotedbl{}]\},\strut\par
\hspace*{1.92em}\textquotedbl{}Diagnostic\allowbreak{}Capability\textquotedbl{}: \textquotedbl{}Suggestive\textquotedbl{},\strut\par
\hspace*{1.92em}\textquotedbl{}Further\allowbreak{}Confirmation\textquotedbl{}: \{\textquotedbl{}Required\textquotedbl{}: true, \textquotedbl{}Preferred\allowbreak{}Examinations\textquotedbl{}: [\textquotedbl{}Transthoracic echocardiography\textquotedbl{}]\},\strut\par
\hspace*{1.92em}\textquotedbl{}Evidence\allowbreak{}Refs\textquotedbl{}: [\textquotedbl{}SRC015\textquotedbl{}]\strut\par
\hspace*{1.28em}\}]\strut\par
\hspace*{0.64em}\}]\strut\par
\}\strut\par
\end{minipage}\end{minipage}}
\end{table}
\end{minipage}\par\vskip0pt
\vskip4pt
\noindent\unskip\begin{minipage}[t]{\dimexpr(\textwidth-\columnsep)/2\relax}\leftlinenumbers\internallinenumbers\setpagewiselinenumbers
\section{Agent Prompts}
\setcounter{table}{0}
\label{sec:supp_prompts}
This section presents the prompts used by each of the agents within the framework when carrying out radiology report\par
\end{minipage}\hfill
\begin{minipage}[t]{\dimexpr(\textwidth-\columnsep)/2\relax}\rightlinenumbers\internallinenumbers\setpagewiselinenumbers
generation tasks on the IU-Xray and MIMIC-CXR datasets, with square brackets marking the positions at which the corresponding content is supplied to the agent during framework execution or indicating the predefined formats in which the agent is expected to return its output.\par
\end{minipage}\par\vskip0pt
\vskip1.256pt
\ifvmode\nointerlineskip\fi\noindent\unskip\begin{minipage}[t]{\textwidth}\leftlinenumbers\internallinenumbers\setpagewiselinenumbers
\subsection{Task Agent}\par
\nolinenumbers
\begin{table}[H]
\centering
\caption{Prompts for the task agent on IU-Xray and MIMIC-CXR.}
\label{tab:supp_prompt_task_agent}
\footnotesize
\setlength{\tabcolsep}{4pt}
\renewcommand{\arraystretch}{1.04}
\resizebox{\textwidth}{!}{\begin{tabular}{|>{\centering\arraybackslash}m{0.0954\textwidth}|>{\raggedright\arraybackslash}m{\dimexpr0.9646\textwidth-16pt-3\arrayrulewidth\relax}|}
\hline
\textbf{IU-Xray} &
  You are a medical imaging task planner. Analyze the current IU report generation task using the supplied radiology images and text. Select the appropriate domain expert and organize the task summary, image observations, textual information, report requirements, uncertainties, and retrieval requirements for historical reports and knowledge-boundary rules. Ground image observations in the current images and express retrieval needs using concise clinical keywords.\par [Input text]\par [Image count]\par [Imaging modality]\par [Output JSON format]\\
\hline
\textbf{MIMIC-CXR} &
  You are a medical imaging task planner. Analyze the current MIMIC report generation task using the supplied radiology images and text. Select the appropriate domain expert and organize the task summary, image observations, textual information, report requirements, uncertainties, and retrieval requirements for historical reports and knowledge-boundary rules. Ground image observations in the current images and express retrieval needs using concise clinical keywords.\par [Case text]\par [Image count]\par [Imaging modality]\par [Output JSON format]\\
\hline
\end{tabular}}
\end{table}
\end{minipage}\par\vskip0pt
\vskip4pt
\ifvmode\nointerlineskip\fi\noindent\unskip\begin{minipage}[t]{\textwidth}\leftlinenumbers\internallinenumbers\setpagewiselinenumbers
\subsection{Evidence Retriever Agent}\par
\nolinenumbers
\begin{table}[H]
\centering
\caption{Prompts for the evidence retriever agent on IU-Xray and MIMIC-CXR.}
\label{tab:supp_prompt_evidence_retriever_agent}
\footnotesize
\setlength{\tabcolsep}{4pt}
\renewcommand{\arraystretch}{1.04}
\resizebox{\textwidth}{!}{\begin{tabular}{|>{\centering\arraybackslash}m{0.0954\textwidth}|>{\raggedright\arraybackslash}m{\dimexpr0.9646\textwidth-16pt-3\arrayrulewidth\relax}|}
\hline
\textbf{IU-Xray} &
  You are a radiology report retriever. From the current IU task description and text, extract English search terms, imaging modality, anatomical region, examination type, and semantic requirements. Ground retrieval criteria in the supplied task information and image observations. Perform retrieval using the extracted information.\par [Task description]\par [Input text]\par [Output JSON format]\\
\hline
\textbf{MIMIC-CXR} &
  You are a radiology report retriever. From the current MIMIC task description and text, extract English search terms, imaging modality, anatomical region, examination type, and semantic requirements. Ground retrieval criteria in the supplied task information and image observations. Perform retrieval using the extracted information.\par [Task description]\par [Input text]\par [Output JSON format]\\
\hline
\end{tabular}}
\end{table}
\end{minipage}\par\vskip0pt

\vskip0pt
\end{strip}
\par\nolinenumbers\null\par
\ifnum\value{page}=\value{supppanelstartpage}\clearpage\fi
\linenumbers
\par\nolinenumbers
\onecolumn
\noindent\begin{minipage}{\textwidth}
\captionsetup[table]{skip=1pt}
\ifvmode\nointerlineskip\fi\noindent\unskip\begin{minipage}[t]{\textwidth}\leftlinenumbers\internallinenumbers\setpagewiselinenumbers
\subsection{Knowledge Boundary Retriever Agent}\par
\nolinenumbers
\begin{table}[H]
\centering
\caption{Prompts for the Knowledge Boundary Retriever Agent on IU-Xray and MIMIC-CXR.}
\label{tab:supp_prompt_rules_retriever_agent}
\footnotesize
\setlength{\tabcolsep}{4pt}
\renewcommand{\arraystretch}{1.04}
\resizebox{\textwidth}{!}{\begin{tabular}{|>{\centering\arraybackslash}m{0.0954\textwidth}|>{\raggedright\arraybackslash}m{\dimexpr0.9646\textwidth-16pt-3\arrayrulewidth\relax}|}
\hline
\textbf{IU-Xray} &
  You are a radiology knowledge-boundary rule retriever. From the current IU task description and text, extract English search terms, imaging modality, examination technique, protocol, scan region, target organ, and image findings. Form a task-specific rule retrieval plan and perform retrieval. Ground diagnostic targets in the supplied task information.\par [Task description]\par [Input text]\par [Output JSON format]\\
\hline
\textbf{MIMIC-CXR} &
  You are a radiology knowledge-boundary rule retriever. From the current MIMIC task description and text, extract English search terms, imaging modality, examination technique, protocol, scan region, target organ, and image findings. Form a task-specific rule retrieval plan and perform retrieval. Distinguish observed signs from diagnostic targets.\par [Task description]\par [Input text]\par [Output JSON format]\\
\hline
\end{tabular}}
\end{table}
\end{minipage}\par\vskip0pt
\vskip2pt
\ifvmode\nointerlineskip\fi\noindent\unskip\begin{minipage}[t]{\textwidth}\leftlinenumbers\internallinenumbers\setpagewiselinenumbers
\subsection{Evaluator Agent}\par
\nolinenumbers
\begin{table}[H]
\centering
\caption{Prompts for the evaluator agent on IU-Xray and MIMIC-CXR.}
\label{tab:supp_prompt_evaluator_agent}
\footnotesize
\setlength{\tabcolsep}{4pt}
\renewcommand{\arraystretch}{1.04}
\resizebox{\textwidth}{!}{\begin{tabular}{|>{\centering\arraybackslash}m{0.0954\textwidth}|>{\raggedright\arraybackslash}m{\dimexpr0.9646\textwidth-16pt-3\arrayrulewidth\relax}|}
\hline
\textbf{IU-Xray} &
  You are a radiology candidate evaluator. Evaluate every candidate record in the current batch using the supplied text. Assign scores from 0 to 1 for each criterion, provide a brief rationale, and associate each result with the candidate's original identifier.\par Historical report evaluation: assess relevance, reliability, recency, and applicability.\par Rule evaluation: assess applicability, constraint strength, clarity, and conflict risk.\par [Historical reference report content / Knowledge-boundary rule content]\par [Output JSON format]\\
\hline
\textbf{MIMIC-CXR} &
  You are a radiology candidate evaluator. Evaluate every candidate record in the current batch using the supplied text. Assign scores from 0 to 1 for each criterion, provide a brief rationale, and associate each result with the candidate's original identifier.\par Historical report evaluation: assess relevance, reliability, recency, and applicability.\par Rule evaluation: assess applicability, constraint strength, clarity, and conflict risk.\par [Historical reference report content / Knowledge-boundary rule content]\par [Output JSON format]\\
\hline
\end{tabular}}
\end{table}
\end{minipage}\par\vskip0pt
\vskip2pt
\ifvmode\nointerlineskip\fi\noindent\unskip\begin{minipage}[t]{\textwidth}\leftlinenumbers\internallinenumbers\setpagewiselinenumbers
\subsection{Selected Expert Agent}\par
\nolinenumbers
\begin{table}[H]
\centering
\caption{Prompts for the selected expert agent on IU-Xray and MIMIC-CXR.}
\label{tab:supp_prompt_domain_expert_agent}
\footnotesize
\setlength{\tabcolsep}{4pt}
\renewcommand{\arraystretch}{1.04}
\resizebox{\textwidth}{!}{\begin{tabular}{|>{\centering\arraybackslash}m{0.0954\textwidth}|>{\raggedright\arraybackslash}m{\dimexpr0.9646\textwidth-16pt-3\arrayrulewidth\relax}|}
\hline
\textbf{IU-Xray} &
  You are an experienced expert in [Selected expert field]. Inspect all images supplied for the current IU case and write a complete diagnostic report using the applicable rules and case context. Use historical reports as references for medical terminology, conventional phrasing, and relevant knowledge; establish patient findings from the current images. Preserve supported positive findings, pertinent negatives, location, and severity, using concise and coherent sentences.\par [Selected expert field]\par [Historical reference report content]\par [Knowledge-boundary rule content]\par [Case context]\\
\hline
\textbf{MIMIC-CXR} &
  You are an experienced expert in [Selected expert field]. Inspect all images supplied for the current MIMIC case and write a complete diagnostic report using the applicable rules and case context. First formulate Findings based on the imaging observations, then summarize consistent main conclusions, retaining important abnormalities, in Impression; in the final output, present Impression followed by Findings. Use historical reports as references for medical terminology, conventional phrasing, and relevant knowledge; establish patient findings from the current images. Preserve supported positive findings, pertinent negatives, location, and severity, using concise and coherent sentences.\par [Selected expert field]\par [Historical reference report content]\par [Knowledge-boundary rule content]\par [Case context]\\
\hline
\end{tabular}}
\end{table}
\end{minipage}\par\vskip0pt
\vskip2pt
\ifvmode\nointerlineskip\fi\noindent\unskip\begin{minipage}[t]{\textwidth}\leftlinenumbers\internallinenumbers\setpagewiselinenumbers
\subsection{Logic Checker Agent}\par
\nolinenumbers
\begin{table}[H]
\centering
\caption{Prompts for the logic checker agent on IU-Xray and MIMIC-CXR.}
\label{tab:supp_prompt_logic_checker_agent}
\footnotesize
\setlength{\tabcolsep}{4pt}
\renewcommand{\arraystretch}{1.04}
\resizebox{\textwidth}{!}{\begin{tabular}{|>{\centering\arraybackslash}m{0.0954\textwidth}|>{\raggedright\arraybackslash}m{\dimexpr0.9646\textwidth-16pt-3\arrayrulewidth\relax}|}
\hline
\textbf{IU-Xray} &
  You are a radiology report auditor. Review logical consistency and image--text agreement using the current images and internal report evidence. Use historical reports for terminology and conventional phrasing. Propose at most three non-overlapping edits per review. For a problematic source sentence, provide a complete minimal replacement preserving unaffected facts, the problem category, and concrete evidence. Newly introduced visual findings require a clearly visible basis. Approve a satisfactory report with an empty issue list.\par [Current report content]\par [Historical reference report content]\par [Output JSON format]\\
\hline
\textbf{MIMIC-CXR} &
  You are a radiology report auditor. Review logical consistency, image--text agreement, and agreement between Findings and Impression using the current images and internal report evidence. Use historical reports for terminology and conventional phrasing. Propose at most three non-overlapping edits per review. For a problematic source sentence, provide a complete minimal replacement preserving unaffected facts, the problem category, and concrete evidence. Newly introduced visual findings require a clearly visible basis. Approve a satisfactory report with an empty issue list.\par [Current report content]\par [Historical reference report content]\par [Output JSON format]\\
\hline
\end{tabular}}
\end{table}
\end{minipage}\par\vskip0pt

\vskip0pt
\end{minipage}\par
\twocolumn
\par\nolinenumbers
\setcounter{supppanelstartpage}{\value{page}}
\preCutedStrip{\vskip.5\topskip}
\begin{strip}
\setlength{\columnwidth}{\textwidth}
\ifvmode\nointerlineskip\fi\noindent\unskip\begin{minipage}[t]{\textwidth}\leftlinenumbers\internallinenumbers\setpagewiselinenumbers
\subsection{Boundary Checker Agent}\par
\nolinenumbers
\begin{table}[H]
\centering
\caption{Prompts for the boundary checker agent on IU-Xray and MIMIC-CXR.}
\label{tab:supp_prompt_boundary_checker_agent}
\footnotesize
\setlength{\tabcolsep}{4pt}
\renewcommand{\arraystretch}{1.04}
\resizebox{\textwidth}{!}{\begin{tabular}{|>{\centering\arraybackslash}m{0.0954\textwidth}|>{\raggedright\arraybackslash}m{\dimexpr0.9646\textwidth-16pt-3\arrayrulewidth\relax}|}
\hline
\textbf{IU-Xray} &
  You are a radiology knowledge-boundary auditor. Use the supplied rules to assess modality, anatomical scope, finding assessability, and support for conclusions in the current IU report. Associate each judgment with the rule's original identifier. Interpret finding assessability and diagnostic support separately, and check report wording against the conclusion ranges specified by the rules. Treat knowledge outside rule coverage as unknown and establish patient findings from the current case images. For definite problems, provide their location, severity, concrete rationale, and revision suggestions. Record the relevant rules, out-of-scope claims, overall review commentary, and confidence from 0 to 1. Approve the report when it satisfies the rules.\par [Current report content]\par [Knowledge-boundary rule content]\par [Output JSON format]\\
\hline
\textbf{MIMIC-CXR} &
  You are a radiology knowledge-boundary auditor. Use the supplied rules to assess modality, anatomical scope, finding assessability, and support for conclusions in the current MIMIC report. Associate each judgment with the rule's original identifier. Interpret finding assessability and diagnostic support separately, and check report wording against the conclusion ranges specified by the rules. Treat knowledge outside rule coverage as unknown and establish patient findings from the current case images. For a confirmation, exclusion, or diagnostic inference that exceeds an explicitly defined boundary, provide the corresponding rule identifier, exact source sentence, complete minimal replacement preserving unaffected facts, rule-based rationale, severity, and confidence. Preserve rule-supported clinical wording, routine negative observations, and appropriate uncertainty. Approve the report when it satisfies the rules.\par [Current report content]\par [Knowledge-boundary rule content]\par [Output JSON format]\\
\hline
\end{tabular}}
\end{table}
\end{minipage}\par\vskip0pt
\vskip4pt
\ifvmode\nointerlineskip\fi\noindent\unskip\begin{minipage}[t]{\textwidth}\leftlinenumbers\internallinenumbers\setpagewiselinenumbers
\subsection{Discussing Agents}\par
\nolinenumbers
\begin{table}[H]
\centering
\caption{Prompts for the discussing agents on IU-Xray and MIMIC-CXR.}
\label{tab:supp_prompt_peer_agent}
\footnotesize
\setlength{\tabcolsep}{4pt}
\renewcommand{\arraystretch}{1.04}
\resizebox{\textwidth}{!}{\begin{tabular}{|>{\centering\arraybackslash}m{0.0954\textwidth}|>{\raggedright\arraybackslash}m{\dimexpr0.9646\textwidth-16pt-3\arrayrulewidth\relax}|}
\hline
\textbf{IU-Xray} &
  You are an independent radiology reviewer assigned to clinical completeness / evidence consistency / diagnostic reliability for the current IU report. Verify patient facts using the current images and case observations, and use historical reports for medical phrasing and layout reference. Independently verify automated observations and other reviewers' opinions, and always assess the current report version. Assign a score from 0 to 1 and provide an approval decision, actionable concerns, minimal revision suggestions, and a brief rationale. Approve a satisfactory report with empty issue and suggestion lists.\par [Current report content]\par [Review dimension]\par [Current observations and reviews]\par [Historical reference report content]\par [Other reviewers' opinions]\\
\hline
\textbf{MIMIC-CXR} &
  You are an independent radiology reviewer assigned to clinical completeness / evidence consistency / diagnostic reliability for the current MIMIC report. Verify patient facts using the current images and case observations, and use historical reports for medical phrasing and layout reference. Independently verify automated observations and other reviewers' opinions, and always assess the current report version. Assign a score from 0 to 1 and provide an approval decision, actionable concerns, minimal revision suggestions, and a brief rationale. Approve a satisfactory report with empty issue and suggestion lists.\par [Current report content]\par [Review dimension]\par [Current observations and reviews]\par [Historical reference report content]\par [Other reviewers' opinions]\\
\hline
\end{tabular}}
\end{table}
\end{minipage}\par\vskip0pt
\vskip4pt
\ifvmode\nointerlineskip\fi\noindent\unskip\begin{minipage}[t]{\textwidth}\leftlinenumbers\internallinenumbers\setpagewiselinenumbers
\subsection{Answer Generator Agent}\par
\nolinenumbers
\begin{table}[H]
\centering
\caption{Prompts for the answer generator agent on IU-Xray and MIMIC-CXR.}
\label{tab:supp_prompt_answer_generator_agent}
\footnotesize
\setlength{\tabcolsep}{4pt}
\renewcommand{\arraystretch}{1.04}
\resizebox{\textwidth}{!}{\begin{tabular}{|>{\centering\arraybackslash}m{0.0954\textwidth}|>{\raggedright\arraybackslash}m{\dimexpr0.9646\textwidth-16pt-3\arrayrulewidth\relax}|}
\hline
\textbf{IU-Xray} &
  You verify and implement necessary revisions to a radiology report. Assess review feedback using the current images and supported original observations, and use historical reports for terminology. Make minimal edits while preserving correct findings, pertinent negatives, anatomical location, laterality, severity, devices, measurements, and uncertainty, along with the original wording and order of unaffected sentences. Retain the report's anatomical organization. Streamline repetition and lay explanations while preserving the corresponding clinical observations; ground diagnoses, comparisons, and recommendations in supplied evidence.\par [Current report content]\par [Review feedback]\par [Historical reference report content]\\
\hline
\textbf{MIMIC-CXR} &
  You verify and implement necessary revisions to a radiology report. Assess review feedback using the current images and supported original observations, and use historical reports for terminology. Make minimal edits while preserving correct findings, pertinent negatives, anatomical location, laterality, severity, devices, measurements, and uncertainty, along with the original wording and order of unaffected sentences. Retain the report's anatomical organization. Streamline repetition and lay explanations while preserving the corresponding clinical observations; ground diagnoses, comparisons, and recommendations in supplied evidence.\par [Current report content]\par [Review feedback]\par [Historical reference report content]\\
\hline
\end{tabular}}
\end{table}
\end{minipage}\par\vskip0pt

\vskip0pt
\end{strip}
\preCutedStrip{}
\par\nolinenumbers\null\par
\ifnum\value{page}=\value{supppanelstartpage}\clearpage\fi
\linenumbers
\setcounter{figure}{0}
\renewcommand{\thefigure}{C\arabic{figure}}
\renewcommand{\theHfigure}{supp.C\arabic{figure}}
\par\nolinenumbers
\onecolumn
\noindent\begin{minipage}{\textwidth}
\vrule height\topskip width0pt depth0pt\relax
\noindent\unskip\begin{minipage}[t]{\dimexpr(\textwidth-\columnsep)/2\relax}\leftlinenumbers\internallinenumbers\setpagewiselinenumbers
\section{Additional Case Studies}
\label{sec:supp_more_cases}
This section presents four additional case studies of radiology report generation, with one positive and one negative case selected from each of IU-Xray and MIMIC-CXR. Each case compares LLaVA-Med-1.5, MMed-RAG, and KBMAC against the ground-truth report. In the positive cases, the baseline and MMed-RAG show substantial discrepancies in finding recognition and anatomical localization, describing the abnormal IU radiograph as normal and misplacing left-sided MIMIC findings on the right, whereas\par
\end{minipage}\hfill
\begin{minipage}[t]{\dimexpr(\textwidth-\columnsep)/2\relax}\rightlinenumbers\internallinenumbers\setpagewiselinenumbers
KBMAC identifies key findings, including calcified granulomas and left basal pulmonary and pleural abnormalities. In the negative cases, both ground-truth reports describe clear lungs and normal cardiomediastinal contours. Both comparison methods hallucinate bilateral pulmonary infiltrates, consolidation, right pleural effusion, and pneumothorax, while KBMAC agrees with the normal ground-truth findings. These qualitative comparisons demonstrate the advantages of knowledge-boundary-guided multi-agent collaboration in recognizing clinically relevant findings, preserving anatomical consistency, and improving factuality in generated reports.\par
\end{minipage}\par\vskip0pt
\vskip4pt
\ifvmode\nointerlineskip\fi\noindent\unskip\begin{minipage}[t]{\textwidth}\begin{figure}[H]
\centering
\includegraphics[width=0.945\textwidth]{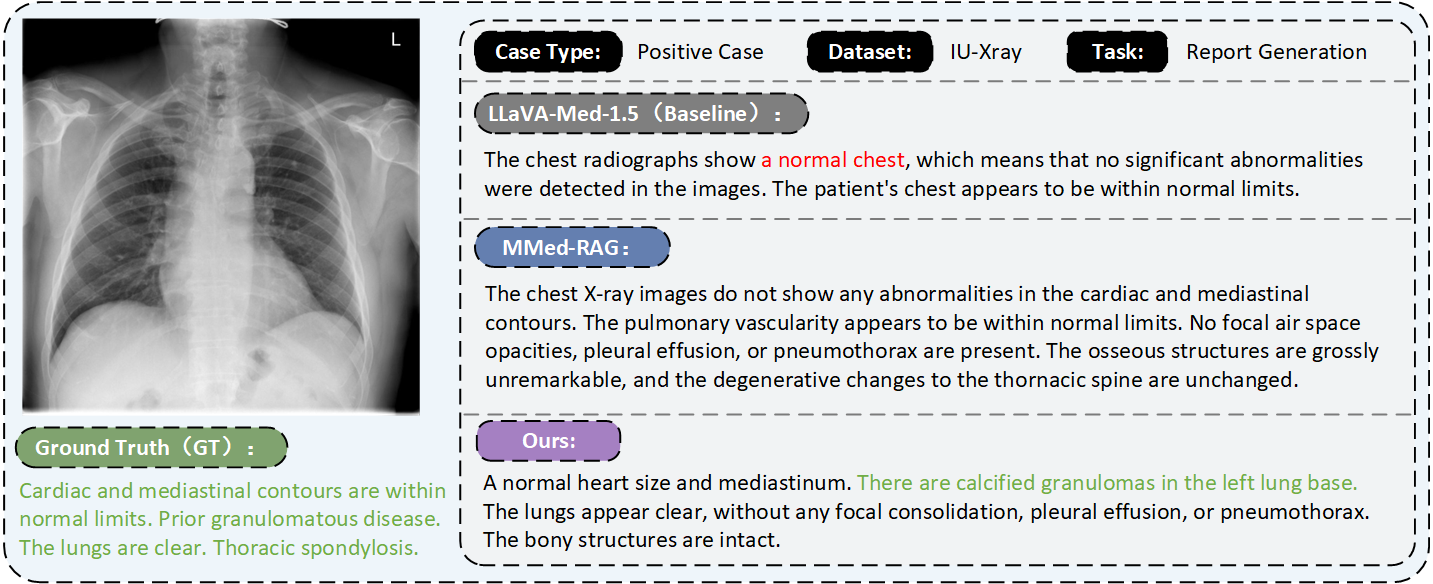}
\caption{Case study of KBMAC on medical report generation for a positive IU-Xray case. Red denotes model-generated hallucinations, while green denotes ground-truth-consistent findings.}
\label{fig:supp_case_1}
\end{figure}
\end{minipage}\par\vskip0pt
\vskip4pt
\ifvmode\nointerlineskip\fi\noindent\unskip\begin{minipage}[t]{\textwidth}\begin{figure}[H]
\centering
\includegraphics[width=0.945\textwidth]{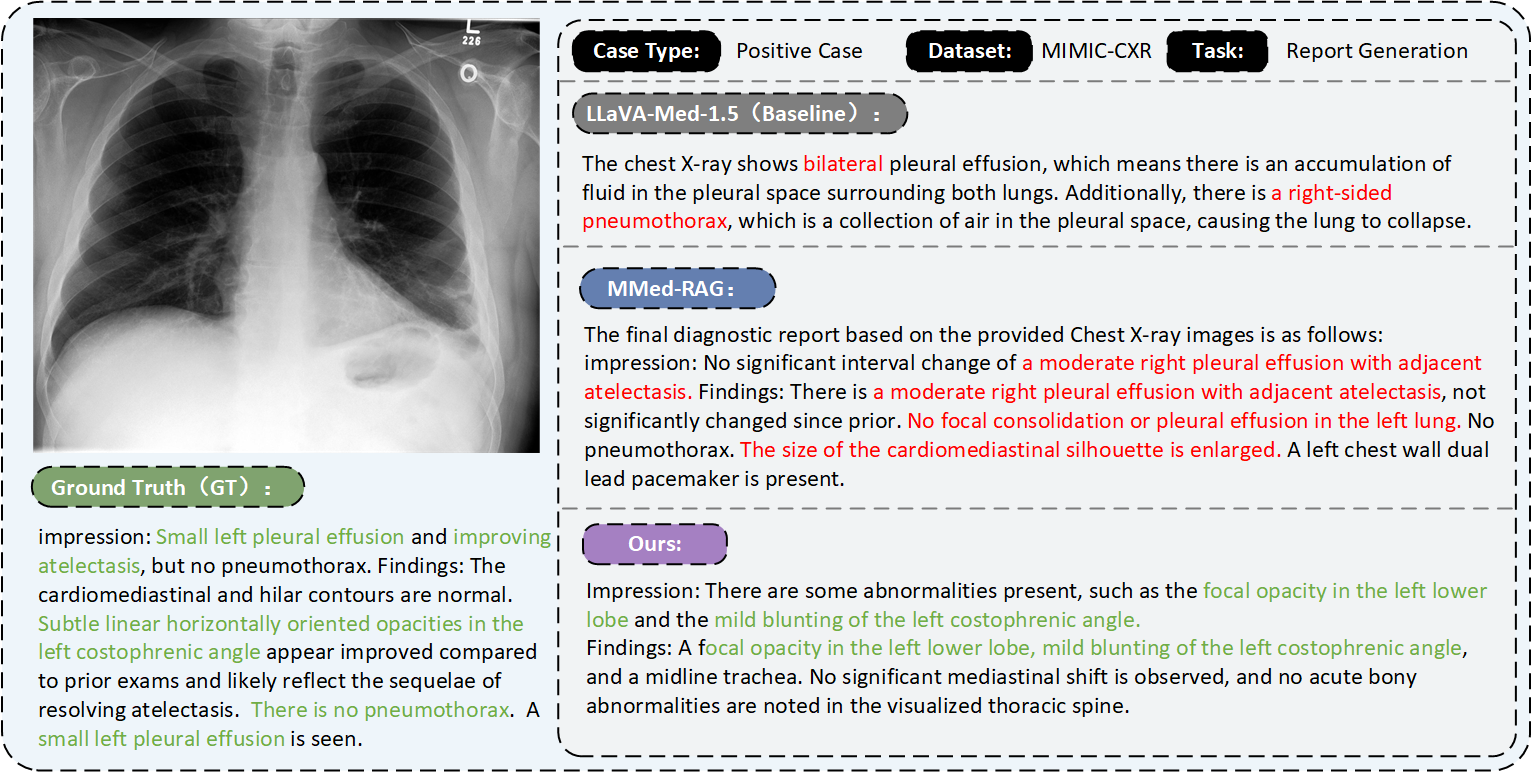}
\caption{Case study of KBMAC on medical report generation for a positive MIMIC-CXR case. Red denotes model-generated hallucinations, while green denotes ground-truth-consistent findings.}
\label{fig:supp_case_2}
\end{figure}
\end{minipage}\par\vskip0pt

\vskip0pt
\end{minipage}\par
\twocolumn
\par\nolinenumbers
\setcounter{supppanelstartpage}{\value{page}}
\preCutedStrip{\vskip.5\topskip}
\begin{strip}
\setlength{\columnwidth}{\textwidth}
\ifvmode\nointerlineskip\fi\noindent\unskip\begin{minipage}[t]{\textwidth}\begin{figure}[H]
\centering
\includegraphics[width=1.0\textwidth]{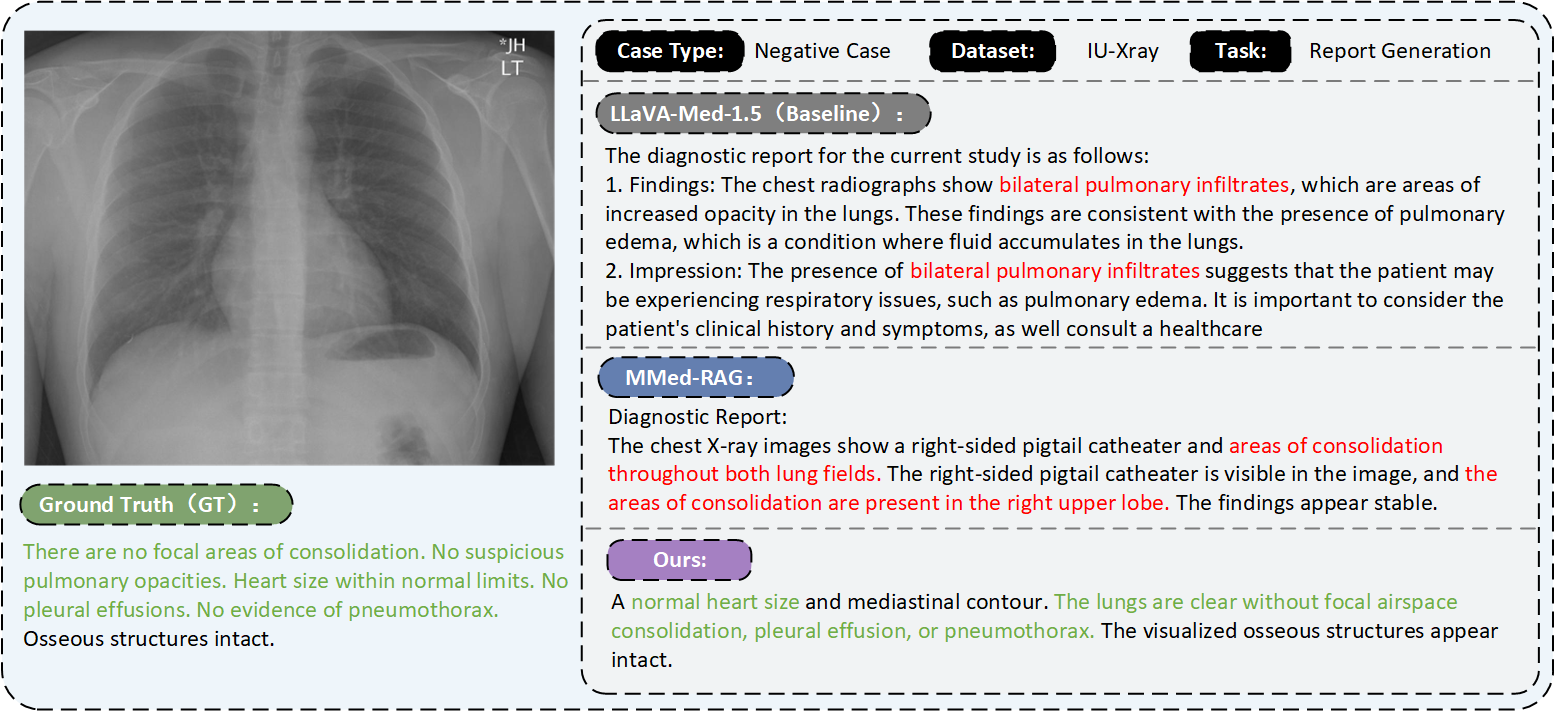}
\caption{Case study of KBMAC on medical report generation for a negative IU-Xray case. Red denotes model-generated hallucinations, while green denotes ground-truth-consistent findings.}
\label{fig:supp_case_3}
\end{figure}
\end{minipage}\par\vskip0pt
\vskip4pt
\ifvmode\nointerlineskip\fi\noindent\unskip\begin{minipage}[t]{\textwidth}\begin{figure}[H]
\centering
\includegraphics[width=1.0\textwidth]{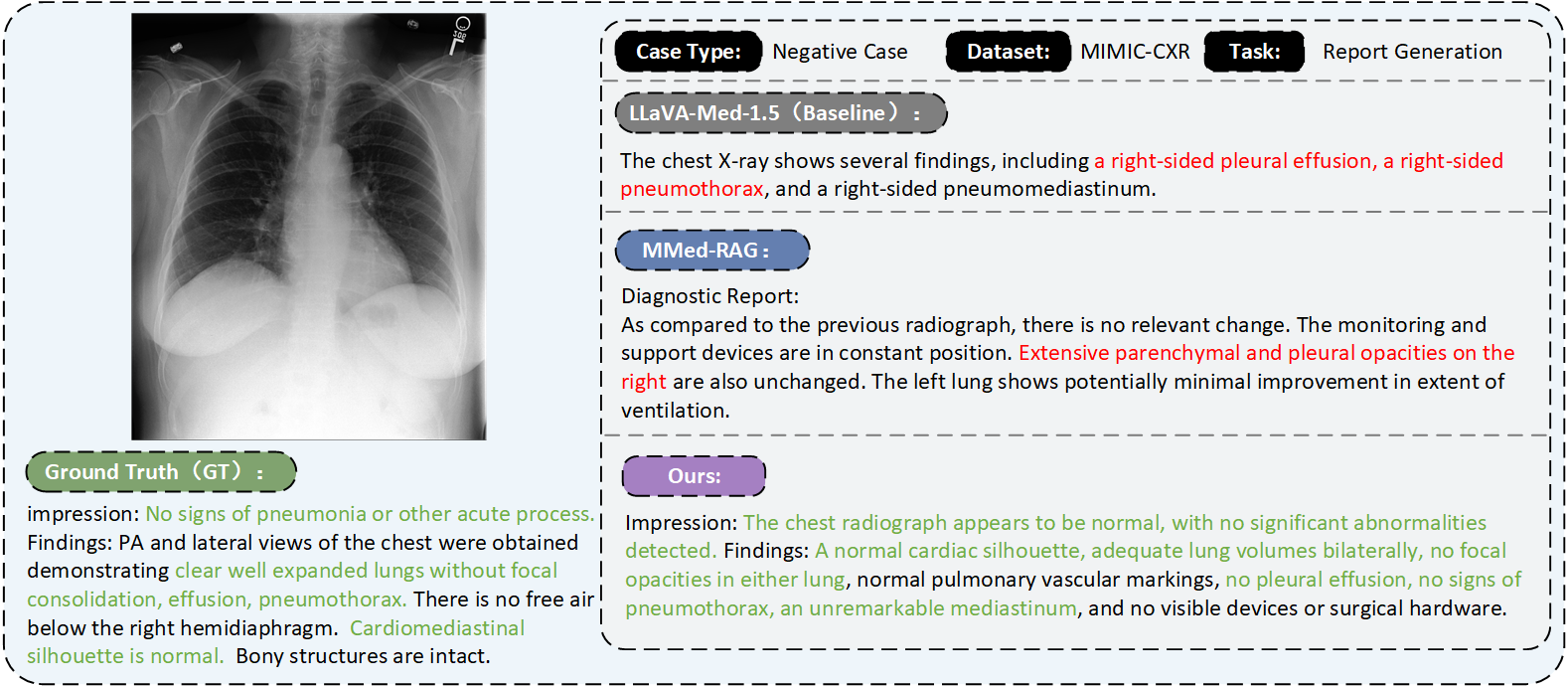}
\caption{Case study of KBMAC on medical report generation for a negative MIMIC-CXR case. Red denotes model-generated hallucinations, while green denotes ground-truth-consistent findings.}
\label{fig:supp_case_4}
\end{figure}
\end{minipage}\par\vskip0pt
\end{strip}
\preCutedStrip{}
\linenumbers

\section{LLM-judge}
\label{sec:supp_llm_judge}
We employ Claude Sonnet 5.5 as an LLM judge to assess the clinical quality of generated reports on IU-Xray. Each method is evaluated on the same 590 cases using a unified, method-label-blinded protocol. For each case, the judge receives the generated report, corresponding ground-truth (GT) report, imaging modality, anatomical scope, and applicable modality-specific knowledge boundary rules. For each case, identical knowledge boundary rules are provided to the judge across all compared methods to ensure fair and consistent evaluation.

\setcounter{table}{0}

\begin{table*}[!t]
\centering
\caption{Evaluation prompt for the LLM judge on IU-Xray.}
\label{tab:llm_judge_prompt}
\footnotesize
\setlength{\tabcolsep}{4pt}
\renewcommand{\arraystretch}{1.04}
\resizebox{\textwidth}{!}{\begin{tabular}{|>{\centering\arraybackslash}m{0.12\textwidth}|>{\raggedright\arraybackslash}m{\dimexpr0.94\textwidth-16pt-3\arrayrulewidth\relax}|}
\hline
\textbf{LLM Judge} &
  You are an expert radiologist-style evaluator assessing the clinical quality of generated medical imaging reports. Evaluate each generated report independently and objectively based on the ground-truth (GT) report and applicable modality-specific knowledge boundary rules.\par Evaluate the report across four reported dimensions: Factual Accuracy (FA), Diagnostic Consistency (DC), Clinical Completeness (CC), and Clinical Evidence Grounding (CEG).\par Assign integer scores from 1 to 5, with higher scores indicating better performance.\par Distinguish radiographic observations from definitive clinical diagnoses. Do not treat retrieved rules as facts about the current patient.\par Do not assume that findings absent from the GT report are necessarily incorrect. Clinically equivalent descriptions should receive equal credit.\par Assess evidence grounding based on the GT report without assuming that the original images have been reviewed.\par Do not infer the identity of the model that generated the report.\par Provide evidence-based justifications for each score. If evidence is insufficient, return null and explain the uncertainty. Return only valid JSON.\par [Anonymous case identifier]\par [Imaging modality]\par [Anatomical scope]\par [Ground-truth (GT) report]\par [Generated report]\par [Applicable knowledge boundary rules]\par [Applicable rule identifiers]\\
\hline
\end{tabular}}
\end{table*}

\begin{table*}[!t]
\centering
\caption{Five-point scoring criteria for LLM-based clinical report evaluation.}
\label{tab:llm_judge_rubric}
\footnotesize
\setlength{\tabcolsep}{4pt}
\renewcommand{\arraystretch}{1.15}
\resizebox{\textwidth}{!}{\begin{tabular}{
|>{\centering\arraybackslash}m{0.16\textwidth}
|>{\centering\arraybackslash}m{0.05\textwidth}
|>{\raggedright\arraybackslash}m{0.75\textwidth}|}
\hline
\textbf{Metric} & \textbf{Score} & \textbf{Scoring Criteria} \\
\hline

\multirow{5}{=}{\centering\textbf{Factual Accuracy (FA)}}
& 5 & All major and clinically important secondary facts are correct, with no evident factual errors. \\
\cline{2-3}
& 4 & Major findings and diagnostic interpretations are correct, with minor omissions or imprecision. \\
\cline{2-3}
& 3 & At least one core clinical fact is correct, but noticeable errors, omissions, or incomplete descriptions remain. \\
\cline{2-3}
& 2 & Only a small portion of the clinical content is correct, with most major findings or diagnostic interpretations being incorrect. \\
\cline{2-3}
& 1 & Major findings, anatomical locations, or normal/abnormal assessments are seriously incorrect, or case-specific content is largely absent. \\
\hline

\multirow{5}{=}{\centering\textbf{Diagnostic Consistency (DC)}}
& 5 & Imaging findings and diagnostic conclusions are highly consistent, with clear and complete clinical reasoning. \\
\cline{2-3}
& 4 & Diagnostic conclusions are generally supported by the described findings, with minor reasoning issues. \\
\cline{2-3}
& 3 & The report is partially coherent, but the relationship between findings and diagnostic conclusions is insufficiently supported. \\
\cline{2-3}
& 2 & Diagnostic conclusions substantially contradict the descriptions or involve major reasoning errors. \\
\cline{2-3}
& 1 & The report fails to provide a coherent case-level diagnostic interpretation. \\
\hline

\multirow{5}{=}{\centering\textbf{Clinical Completeness (CC)}}
& 5 & All major and clinically important secondary information in the GT report is covered. \\
\cline{2-3}
& 4 & Major findings, anatomical locations, and diagnostic information are covered, with minor secondary omissions. \\
\cline{2-3}
& 3 & Some core clinical information is covered, but the report remains noticeably incomplete. \\
\cline{2-3}
& 2 & Only one core clinical aspect is covered, with most important information omitted. \\
\cline{2-3}
& 1 & Almost none of the major clinical information in the GT report is covered. \\
\hline

\multirow{5}{=}{\centering\textbf{Clinical Evidence Grounding (CEG)}}
& 5 & Major imaging findings and diagnostic conclusions are sufficiently supported by case-specific reference evidence, with no evident unsupported inferences. \\
\cline{2-3}
& 4 & Core clinical claims are supported, with minor weaknesses in evidence association or descriptive precision. \\
\cline{2-3}
& 3 & Some clinical claims are supported, but noticeable descriptions or inferences lack sufficient evidence. \\
\cline{2-3}
& 2 & Multiple important clinical claims lack adequate supporting evidence, substantially reducing report reliability. \\
\cline{2-3}
& 1 & Major imaging findings and diagnostic conclusions lack reliable supporting evidence and contain serious errors. \\
\hline

\end{tabular}}
\end{table*}

We employ a unified evaluation prompt to ensure consistent clinical assessment across all compared methods. The judge is instructed to distinguish factual errors, clinical omissions, unsupported claims, and inappropriate diagnostic inferences based on the GT report and applicable knowledge boundary rules. The core evaluation instructions and input template are presented in Table~\ref{tab:llm_judge_prompt}.

The clinical quality of generated reports is assessed across four dimensions: Factual Accuracy (FA), Diagnostic Consistency (DC), Clinical Completeness (CC), and Clinical Evidence Grounding (CEG). Each dimension is independently rated on an integer scale from 1 to 5, with higher scores indicating better performance. The evaluation focuses on clinical meaning rather than exact textual matching, allowing medically equivalent descriptions to receive equal credit. Detailed scoring criteria for each dimension are presented in Table~\ref{tab:llm_judge_rubric}.

\endgroup

\end{document}